\documentclass[twocolumn,prd,aps,superscriptaddress,preprintnumbers,tightenlines,showpacs,nofootinbib,eqsecnum,amsfonts,amsmath]{revtex4-2}
\usepackage{placeins}
\usepackage{color}
\usepackage{calc}
\usepackage{amsmath,amssymb,graphicx}
\usepackage{bm}
\usepackage{times}
\usepackage[varg]{txfonts}
\usepackage[colorlinks = true,
            linkcolor = BrickRed,
            urlcolor  = TealBlue,
            citecolor = MidnightBlue,
            anchorcolor = blue]{hyperref}
\usepackage{float}
\usepackage{dcolumn}
\usepackage[nolist,nohyperlinks]{acronym}
\usepackage{xspace}
\usepackage[abs]{overpic}
\usepackage{pict2e}
\usepackage{enumitem}
\usepackage[usenames,dvipsnames]{xcolor}
\usepackage[utf8]{inputenc}
\usepackage{acronym}
\usepackage{gensymb}
\usepackage{cleveref}
\usepackage[normalem]{ulem}
\usepackage{longtable}
\usepackage{multirow}
\usepackage{lipsum}
\usepackage{mathtools}
\usepackage{pifont}

\usepackage{multirow}
\usepackage{colortbl}

\newcommand{\Mchirp}{\mathcal{M}_{c}}
\newcommand{\Msol}{{\, \rm M}_\odot}
\newcommand{\SNR}{\mathrm{SNR}}
\newcommand{\phenomhm}{\texttt{IMRPhenomHM}}
\newcommand{\phenomxhm}{\texttt{IMRPhenomXHM}}
\newcommand{\phenomthm}{\texttt{IMRPhenomTHM}}
\newcommand{\phenomtphm}{\texttt{IMRPhenomTPHM}}
\newcommand{\phenomtehm}{\texttt{IMRPhenomTEHM}}
\newcommand{\phenomd}{\texttt{IMRPhenomD}}
\newcommand{\seobfourrom}{\texttt{SEOBNRv4HMROM}}
\newcommand{\seobfiverom}{\texttt{SEOBNRv5HMROM}}
\newcommand{\seobfour}{\texttt{SEOBNRv4HM}}
\newcommand{\seobfive}{\texttt{SEOBNRv5HM}}
\newcommand{\seobfivep}{\texttt{SEOBNRv5PHM}}
\newcommand{\seobfivee}{\texttt{SEOBNRv5EHM}}
\newcommand{\nrhybsur}{\texttt{NRHybSur3dq8}}
\newcommand{\sxs}{\texttt{SXS}}
\newcommand{\spec}{\texttt{SpEC}}
\newcommand{\scird}{\texttt{SciRDv1}}
\newcommand{\lisabeta}{\texttt{lisabeta}}

\newcommand{\sYlm}{{}_{-2}Y_{\ell m}}

\newcommand{\sYlminusmstar}{{}_{-2}Y_{\ell, -m}^{*}}

\usepackage{subfigure}

\usepackage{placeins}

\usepackage{booktabs}

\newcommand{\be}{\begin{equation}}
\newcommand{\ee}{\end{equation}}
\newcommand{\bsub}{\begin{subequations}}
\newcommand{\esub}{\end{subequations}}
\newcommand{\nn}{\nonumber}

\begin{document}

 \title{Assessing waveform errors for aligned-spin massive black hole binaries observed with LISA}

\author{Sylvain Marsat}
\affiliation{Université de Toulouse, CNRS/IN2P3, L2IT, Toulouse, France}

\begin{abstract}
	LISA is expected to detect signals from the coalescences of Massive Black Hole Binaries (MBHBs) with large signal-to-noise ratios, up to several thousands. This will open an unprecedented science case, but poses stringent requirements on the accuracy of our approximate waveform models used in data analysis, in order to ensure that systematic errors do not bias these high-precision measurements. In this work, we explore the effect of waveform systematics on MBHBs in LISA, considering only the simple case of spin-aligned, quasi-circular systems, including a limited set of higher harmonics in the waveforms. We inject numerical relativity (NR) surrogate waveforms taken as a reference and recover with various state-of-the art Fourier-domain waveform templates.. We use both Bayesian parameter esimation and approximate estimations of the biases. Significant biases are found to be common with the waveform templates tested, with a strong dependency on total mass, heavier systems being more merger-dominated on top of having a higher signal-to-noise ratio. For a smaller set of high-mass systems with short merger-dominated signals, we also inject NR simulations and recover with an NR surrogate in the time domain; we obtain biases that are significantly reduced, but still non-negligible at the high-mass end of our test. We find that a mismatch-based approximate measure of the importance of biases to be typically pessimistic, but sometimes saturated. We highlight the interplay between systematics and multimodalities in the sky posteriors: systematic errors can reverse the hierarchy between modes in the sky, leading to biased posteriors favoring the wrong sky mode.
\end{abstract}

 \maketitle






\section{Introduction}\label{sec:introduction}

With a launch scheduled in$\sim 2035$, the Laser Interferometer Space Antenna (LISA)~\cite{LISA:2024hlh} will open a new low-frequency window in the gravitational wave (GW) spectrum. Among its primary targets, the coalescence signals from massive black hole binaries (MBHBs) will be detectable in the entire Universe. These binaries cover the range in total mass $M \in [10^4, 10^7] \Msol$, and are expected to form a population of sources extending from the nearby universe to high redshifts at $z\sim 20$~\cite{Volonteri:2010wz, Inayoshi:2019fun, Valiante:2020zhj, Dong-Paez:2023qlf, LISA:2022yao}; event rates are uncertain, they could range from a less than one event to hundreds of events per year, depending on the model~\cite{Klein:2015hvg, Barausse:2020mdt, Barausse:2023yrx, 2026arXiv260500092I}.

Thanks to the high sensitivity of LISA, these MBHB signals are expected to reach signal-to-noise ratios (SNRs) in the range of a few hundreds to a few thousands~\cite{LISA:2024hlh}, which will bring GW astronomy into a new era of high-precision science. This will allow for the determination of the physical parameters of these black hole binaries with unrivalled precision, and for testing General Relativity (GR) by looking for deviations from theoretical waveforms at an unprecedented level~\cite{LISA:2022kgy}. The best localized sources might also be open for the hunt for electromagnetical (EM) counterparts to the coalescence~\cite{LISA:2022yao}, opening possible applications in multi-messenger astronomy and GW cosmology~\cite{LISACosmologyWorkingGroup:2022jok}.

However, as is well known in GW astronomy, the promises of this future high-precision science come together with stringent demands on the accuracy of our waveform models~\cite{LISAConsortiumWaveformWorkingGroup:2023arg}. Their imperfections in reproducing true GR signals will introduce systematic errors in the analysis. While the noise level in the current ground-based detectors such as LIGO-Virgo-KAGRA (LVK) might produce statistical uncertainties expected to drown out these systematics, for LISA and for the future third-generation (3G) detectors Einstein Telescope and Cosmic Explorer, the higher SNR levels could make these imperfections emerge from the noise and cause systematic biases. In turn, this could cause misinterpretations of the data, for instance with a false detection of a deviation from GR.

In the absence of an exact solution to the two-body problem in GR, GW data analysis relies on approximate waveform models, that incorporate information from different sources to build an inpiral-merger-ringdown (IMR) waveform: perturbative results from post-Newtonian (PN) theory valid for the inspiral~\cite{Blanchet:2013haa}, Numerical Relativity (NR) simulations that evolve the 3+1 Einstein equations and cover the last orbits and the merger-rindown phase~\cite{Pretorius:2005gq, Baker:2005vv, Campanelli:2005dd, Scheel:2008rj}, and Self-Force (SF) results valid at high mass ratio~\cite{Barack:2018yvs}. Different families of models combine these informations in different ways: phenomenological waveforms built as piecewise analytic fits~\cite{Husa:2015iqa, Khan:2015jqa, London:2017bcn, Pratten:2020fqn, Garcia-Quiros:2020qpx, Estelles:2020twz, Thompson:2023ase}, effective-one-body waveforms~\cite{Cotesta:2018fcv, Cotesta:2020qhw, Nagar:2018zoe, Pompili:2023tna}, and numerical relativity surrogates~\cite{Blackman:2015pia, Varma:2018mmi}. Waveform models have experienced a very active development in the last years, now incorporating higher modes and spin precession~\cite{Ramos-Buades:2023ehm, Albanesi:2025txj, Estelles:2021gvs, Varma:2019csw}, with the newest models including eccentricity as well~\cite{Gamboa:2024hli, Gamboa:2026jht,  Albanesi:2025txj, Planas:2025feq}.

Waveform systematics have been explored extensively in the context of LVK observations. The detailed analysis of individual events, such as \texttt{GW231132}~\cite{LIGOScientific:2025rsn}, a particularly massive event, or \texttt{GW230814}~\cite{LIGOScientific:2025cmm}, a loud single-detector event, have shown disagreement between the waveforms currently in use. This indicates that, at least in part of the parameter space, our waveforms might need to be improved, already at the moderate SNRs of LVK observations. Since 3G detectors will encounter a similar issue as LISA, a number of works assessed the systematics for current and future ground-based detectors~\cite{Dhani:2024jja, Kapil:2024zdn}, including a very recent effort to map biases with Neural Posterior Estimation tools~\cite{Clyne:2026ceu}. Systematics can come from the intrinsic inaccuracy of the waveforms themselves, but also form ignoring certain physical elements in the problem; namely, ignoring precession, or, as was done in most of GW astronomy until recently, neglecting eccentricity. Numerous studies, that we will not cite here, investigated the consequences of these systematics in relation to false detections of effects on the waveforms such as environmental effects, gravitational lensing, and deviations from GR.

The LISA case has not been explored as comprehensively. Such recent studies turned to the question of the numerical relativity resolution needed for LISA~\cite{Ferguson:2020xnm, Jan:2023raq}, of the effect of missing higher harmonics in the signal~\cite{Pitte:2023ltw, Yi:2025pxe, Yi:2026ucv}, and of the effect of systematics on the analysis of quasi-normal modes (QNMs)~\cite{Toubiana:2023cwr}.

The purpose of the present study is quite simple: to assess quantitatively whether our waveform models are accurate enough to enable the full scientific potential of LISA, and how much they should be improved. Given the very large SNRs at play, we do expect some biases in the analyses of the loudest signals; but how far are we from the target ? We will answer this question, at least partially, across the parameter space of LISA MBHBs. We will also explore the specificities of the LISA case compared to other detector networks. MBHB posteriors in LISA can feature sky multimodalities, that can play a role by interacting with systematics. Another important aspect of LISA is that the data stream is inhabited by many superposed signals, requiring a global fit across multiple sources and noise model; as a result, the residuals left by the imperfect subtraction of MBHB signals could affect the analysis of other sources, and need to be quantified. 

A secondary objective of this study is to try and test error assessment tools themselves. The builders of waveform models traditionally rely on pointwise mismatch computations (where only trivial parameters are optimized over), comparing their model to NR data taken as the reference; but the translation of these mismatches to parameter biases is unclear. A rule of thumb can be used to relate mismatch requirement and SNR level, but it needs to be checked against a more complete analysis.

Throughout this work, we will limit ourselves to the case of spin-aligned circularized binaries, with a predefinite higher-modes content. The precessing and precessing-eccentric cases are very relevant astrophysically for LISA, and expected to be more challenging for our current waveform accuracy, but they are more difficult to assess in terms of convention matching and needed computation volume. We will also use a somewhat simplified LISA response with equal armlengths for the constellation, under the assumption that the accuracy of the waveforms and instrumental response are orthogonal questions. 

We will leave aside another important question, that of mitigation of the errors. In the absence of perfect waveforms, it has been proposed that waveform models should be probabilistic and come with their own uncertainty. This uncertainty could then be parametrized and marginalized over, either in the form of an agnostic parametrization akin to a calibration envelope~\cite{Bachhar:2024olc, Khan:2024whs, Kumar:2025nwb}, or using internal model parameters that were calibrated to NR~\cite{Pompili:2024yec}. We will investigate these approaches in future work.

Finally, we note another simultaneous and independent study on the same subject~\cite{Abbondanza_inprep}, using the time-domain waveform models \seobfive{}-\seobfivep{}-\seobfivee{}~\cite{Pompili:2023tna, Ramos-Buades:2023ehm, Gamboa:2024hli} and \phenomthm{}-\phenomtphm{}-\phenomtehm{}~\cite{Estelles:2020twz, Estelles:2021gvs, Planas:2025feq}, exploring systematics due to waveform differences but also due to ignoring eccentricity. The results of that study are complementary to ours.

The paper is organized as follows: we start with an introductory description of the effects of waveform errors in Sec.~\ref{sec:waveform_errors}. We present our methodology in Sec.~\ref{sec:methodology}, detailing the waveforms, instrumental response, and statistical tools that we use, as well as our two analysis settings, Fourier-domain and time-domain. In Sec.~\ref{sec:illustration}, we present example Fourier-domain parameter estimation runs in details, exemplifying the consequences of waveform errors. Sec.~\ref{sec:exploration} extends this analysis on a large set of simulations to explore parameter space. Sec~\ref{sec:nr_injections} presents the results obtained in our alternate time-domain analysis. We conclude with a discussion in Sec.~\ref{sec:discussion}.

\section{The effect of waveform errors}\label{sec:waveform_errors}

\subsection{Definitions}\label{subsec:waveform_errors_definitions}

We start by introducing a few standard definitions that will be required for the discussion. In this section, we simplify the notations, ignore the detector response and denote the GW signals as $h$, the noise realization as $n$, and the data stream as $d = h + n$. We will consider a single detector channel with a noise power spectral density (PSD) $S_{n}(f)$, and assume Gaussian stationary noise. We define $(\bm{a}|\bm{b})$ as the usual noise-weighted inner product in the Fourier domain:
\be
	( \bm{a} |  \bm{b} ) = 4\mathrm{Re} \int_{f>0} \frac{df}{S_{n}(f)} \tilde{a}(f) \tilde{b}^{*}(f) \,.
	\label{eq:def_innerproduct}
\ee
The signals depend on $\bm{\theta}$, the set of physical parameters describing the source: masses (all masses are detector-frame masses), spins, extrinsic parameters. Data-like vectors $d$, $h$, and $n$ are $N$-dimensional where $N$ is the length of the data segment, while $\bm{\theta}$ is $d$-dimensional where $d$ is the dimension of the physical parameter space; for spin-aligned, circularized binary black holes, $d$=11. Under the assumptions of Gaussianity and stationarity for the noise, the likelihood is given by
\be
    \ln \mathcal{L} (\bm{\theta}) = \ln p(d | \bm{\theta}) = -\frac{1}{2} \left( d - h(\bm{\theta}) | d - h(\bm{\theta}) \right) + \mathrm{const} \,,
	\label{eq:def_likelihood}
\ee
with a normalization constant that we will ignore, and Bayes theorem relates this likelihood to the posterior for the physical parameters as
\be
	p(\bm{\theta} | d) = \frac{p(d | \bm{\theta} ) p(\bm{\theta})}{p(d)} \,,
\ee
where $p(\bm{\theta})$ is the prior, and $p(d)$ is the evidence and will only play the role of a normalization factor. The signal-to-noise ratio (SNR) will have for us the meaning of the optimal matched-filter SNR, as $\rho^{2} = (h|h)$. Ignoring waveform systematics for the moment, for a true signal at the parameters $\bm{\theta}_{\rm tr}$, by linearizing the signal  the posterior can be approximated by the Fisher matrix
\be
	\bm{\Gamma}_{ij} \equiv (\partial_{i} h | \partial_{j} h)_{\bm{\theta} = \bm{\theta}_{\rm tr}} \,,
\ee
with $\partial_{i} h$ the signal derivative with respect to the $i$-th parameter in $\bm{\theta}$. The approximate covariance of the posterior is then the inverse of the Fisher matrix, $\bm{\Gamma}^{-1}$. The Fisher matrix approach is only valid in the high-SNR regime, or rather in the regime where the posterior of GW parameters becomes sufficiently Gaussian, which is heavily source and detector-dependent. It is known to come with multiple limitations~\cite{Vallisneri:2007ev}: being local, it does not resolve multimodalities in the likelihood surface, it is vulnerable to near-exact parameter degeneracies, and requires to take care of the numerical instabilities of both the signal derivatives and the Fisher matrix inversion.

We use the following notations for the masses and spin parameters throughout the paper: if $m_{1}$, $m_{2}$ are the masses of the two black holes, the total mass is $M=m_{1}+m_{2}$, the mass ratio follows the convention $q=m_{1}/m_{2}>1$, and the chirp mass is $\mathcal{M}_{c} = (m_{1}m_{2})^{3/5}/M^{1/5}$. The spin variables are defined from the individual aligned-spin components $\chi_{1},\chi_{2}\in [-1,1]$ as $\chi_{\pm}=(m_{1} \chi_{1} \pm m_{2} \chi_{2}) / M$; note that $\chi_{+}$ is often denoted as $\chi_{\rm eff}$ in the literature. All masses are detector-frame (redshifted) masses.

\subsection{Biases}\label{subsec:biases}

Intuitively, the effect of systematic waveform errors is quite clear: the waveform model used for data analysis is imperfect, which induces a systematic shift, or bias, from the true parameters; this bias is SNR-independent. At low SNR, the bias might be smaller than the width of the posterior distribution on parameters, a regime where it remains insignificant. As the SNR increases, however, a point is reached where statistical errors become smaller than the bias, and the resulting posterior becomes confidently wrong, excluding the true value of the source parameters with high confidence.

To formalize this, we now distinguish between the true signals $h_{\rm tr}(\bm{\theta})$, and the approximate waveform model that we have to use for data analysis, $h_{\rm m}(\bm{\theta})$. Both live on different $d$-dimensional submanifolds of the $N$-dimensional data vector space. We label the true physical parameters as $\bm{\theta}_{\rm tr}$. In the absence of a noise realization, $n \equiv 0$, the log-likelihood~\eqref{eq:def_likelihood} when using the approximate waveform model is now
\be
    \ln \mathcal{L}_{\rm m} (\bm{\theta}) = -\frac{1}{2} \left( h_{\rm tr}(\bm{\theta}_{\rm tr}) - h_{\rm m}(\bm{\theta}) | h_{\rm tr}(\bm{\theta}_{\rm tr}) - h_{\rm m}(\bm{\theta}) \right) \,,
	\label{eq:likelihood_different_wf}
\ee
with the normalization convention where $\ln \mathcal{L}_{\rm m} (\bm{\theta}_{\rm bf}) \leq 0$ and the value 0 would be a perfect reconstruction. The likelihood will be maximized at the point of closest approach $\bm{\theta}_{\rm bf} = \mathrm{Argmax}_{\bm{\theta}} \ln \mathcal{L} (\bm{\theta}) $. This max-likelihood point is shifted due to the difference between $h_{\rm m}$ and $h_{\rm tr}$, which translates into a bias $\bm{b} = \bm{\theta}_{\rm bf} - \bm{\theta}_{\rm tr}$. The presence of this bias also gives rise to an incompressible residual left in the data when subtracting the approximate signals $\delta h  = h_{\rm m} (\bm{\theta}_{\rm bf}) - h_{\rm tr}(\bm{\theta}_{\rm tr})$, with SNR $ \rho^{2}_{\rm resid} = \left( \delta h  | \delta h \right) $.

The best-fit parameters are the result of an optimization problem, and satisfy the conditions
\be
	0 = \left. \left( \partial_{i} h_{\rm m} (\bm{\theta}) | h_{\rm tr}(\bm{\theta}_{\rm tr}) - h_{\rm m}(\bm{\theta}) \right) \right|_{\bm{\theta} = \bm{\theta}_{\rm bf}} \,.
\ee
When investigating waveform systematics, we know the injected true parameters and we are looking for the best-fit parameters, which requires in principle a multi-dimensional exploration of the likelihood surface. Alternatively, as an extension of the Fisher matrix approach, we can build esimates for the biases by using the same linearized-signal approximation. The result is~\cite{Flanagan:1997kp, Cutler:2007mi}
\be\label{eq:cv_bias}
	\bm{b}^{i} = \bm{\theta}_{\rm bf}^{i} - \bm{\theta}_{\rm tr}^{i} \simeq \left[ (\bm{\Gamma}^{-1}_{\rm m} )_{ij} \left( \partial_{i} h_{\rm m} |  h_{\rm m} - h_{\rm tr} \right) \right]_{\bm{\theta} = \bm{\theta}_{\rm tr}} \,,
\ee
where $\bm{\Gamma}^{-1}_{ij}$ is the Fisher covariance evaluated with the approximate templates $h_{\rm m}$, and all quantities are evaluated at the true parameters $\bm{\theta}_{\rm tr}$. This is called the Cutler-Vallisneri formalism for biases. While much quicker to evaluate than a full sampling of the poterior, this formalism shares the challenges of the Fisher matrix in terms of numerical stability; in addition, it is stricly based on a local computation, and as such is intrinsically limited in capturing severe biases. It should also be noted that, contrarily to the Fisher approach, the validity of the Cutler-Vallisneri approach does not really depend on SNR (the bias itself is SNR-independent, while its significance is SNR-dependent), but on the curvature of the likelihood surface, as we ignored high-order derivatives in the linearized signal approximation.

The presence of noise causes a similar modification of the posterior, with a shift given in the Cutler-Vallisneri framework by
\be
	\bm{b}^{i}_{\rm noise} \simeq - \left[ (\bm{\Gamma}^{-1}_{\rm m} )_{ij} \left( \partial_{i} h_{\rm m} |  n \right) \right]_{\bm{\theta} = \bm{\theta}_{\rm tr}} \,,
\ee
which will shift the peak of the posterior distribution roughly by the posterior width itself, with the statistical variance $\langle \bm{b}^{i}_{\rm noise} \bm{b}^{j}_{\rm noise} \rangle \simeq (\bm{\Gamma}^{-1}_{\rm m} )_{ij} $. In this work, we will focus on waveform errors and always set the noise realization to zero. 

The parameter biases become signficant when they become larger that the statistical uncertainties described by the width of the posterior, that is to say when
\be
	|\bm{b}^{i}| / \sigma(\bm{\theta}^{i}) \gtrsim 1 \,,
\ee
where $\sigma(\bm{\theta}^{i})$ is the 1-sigma uncertainty for the parameter $i$. In this comparison, the bias is fixed, while the uncertainty has the (approximate) scaling $\sigma(\bm{\theta}^{i}) \propto 1/\mathrm{SNR}$.

In this article, we will combine different levels of analysis, each with different levels of robustness and computing cost:
\begin{itemize}
	\item the Cutler-Vallisneri approach~\eqref{eq:cv_bias}, the least reliable but with a computing cost of the order of seconds;
	\item direct likelihood optimization, where the maximization of the likelihood~\eqref{eq:likelihood_different_wf} is treated as a (local) optimization problem for a function; in practice, we use the simple Nelder-Mead algorithm (detailed in Sec.~\ref{subsubsec:cv_nm}), and the computing cost is seconds to minutes with a few hundreds to thousands of likelihood evaluations;
	\item full parameter estimation, making use of parallel tempering to maximize the robustness of the parameter exploration, keeping the max-$\ln \mathcal{L}$ value found by the sampler as the optimum; the computing cost here is multiple hours with millions of likelihoods required.
\end{itemize}

\subsection{Mismatches and the distinguishibility criterion}\label{subsec:mismatch}

In order to assess waveform accuracy, waveform modelers often rely on a simplified error metric, called the mismatch. In the absence of exact General Relativity waveforms, the reference, target waveforms are usually taken to be high-resolution NR waveforms~\cite{Scheel:2025jct}. The mismatch between a template $h$ and a reference waveform $h^{0}$ is the normalized error
\be\label{eq:def_mismatch_symbolic}
	\mathrm{MM}(h, h^{0}) = 1 - \mathrm{max}_{ \Delta t, \varphi, \dots} \frac{(h | h^{0})}{\sqrt{(h | h)} \sqrt{(h^{0} | h^{0})}} \,,
\ee 
where both waveforms are evaluated at the same set of intrinsic parameters (masses, spins, \dots). The mismatch is positive, with value 0 for a perfect match, and the normalization eliminates any dependence on distance (and SNR).

There are different conventions for the definition of the mismatch, depending on whether a detector response is included, and depending on which parameters are optimized over. It is customary to at least optimize over a time shift and phase shift, since the conventions for the reference time and phase might differ from model to model. In this work, we will use a definition combining the two polarizations $h_{+}$ and $h_{\times}$, and optimize over time, phase and the polarization angle (as is done in~\cite{Blackman:2017dfb}); the details are given in App.~\ref{app:mismatch_definition}.

The mismatch provides a simple error metric for fixed intrinsic parameters, on a singular normalized scale. However, relating it to the parameter bias is not obvious. An effective prescription often used in the literature is the \textit{mismatch criterion} (also known as the distinguishibility criterion or Lindblom criterion)~\cite{Lindblom:2008cm}. Following the derivation in~\cite{Chatziioannou:2017tdw}, one can use the mismatch as a measure of the likelihood at the true parameters, take a Gaussian model for the posterior, and, assuming that the best-fit value of the likelihood is a perfect reconstruction, which provides a conservative estimate on the mismatch required~\cite{Toubiana:2024car, Thompson:2025hhc}, compute the level of mismatch corresponding to the true parameters being one-sigma away from the best-fit ones. This gives the condition
\be\label{eq:mismatch_criterion}
	\mathrm{MM}(h, h^{0}) < \frac{d}{2 \mathrm{SNR}^{2}} \,.
\ee
The prefactor $d$ for the dimension is approximate here. Some parameters are easier to asborb than others by shifting the other parameters, and the mismatch is already optimized over time and phase, and in our convention polarization. Below, we will somewhat arbitrarily keep the full dimension $d=11$ for our quantitative illustrations.

The overall scaling of $\propto 1/\mathrm{SNR}^{2}$ for the required mismatch, however, is robust and stems directly from the quadratic nature of the Gaussian log-likelihood. As a result, the LISA MBHB SNRs reaching several thousands would require mismatches of $10^{-5}$-$10^{-6}$, which represent extreme accuracy in waveform modelling. The mismatch criterion is often considered too pessimistic; one of our goals is to explore to which extent that might be the case, with concrete examples.

We also note that it has been proposed in~\cite{Toubiana:2024car} that this mismatch criterion should be improved; for the probabilistic argument to be consistent, we should not assume a perfect reconstruction at the best-fit parameters, and use the max-likelihood achieved with the approximate waveform as the peak of the Gaussian distribution modelling the posterior. We will see in fact that this criticism is warranted, as the maximum likelihood found in parameter estimation runs indicate sizeable residuals after optimizing on all physical parameters.

\section{Methodology}\label{sec:methodology}

\subsection{Waveform models}\label{subsec:waveform_models}

As stated above, in this study we will restrict ourselves to the case of circularized spin-aligned binaries, that is to say that we will ignore spin-induced precession and eccentricity. The motivation for this is practical and not astrophysical: LISA MBHBs are expected to feature misaligned spins and eccentricity~\cite{Klein:2015hvg, Barausse:2020mdt, Barausse:2023yrx, Bonetti:2018tpf} (with potentially subpopulations with mostly aligned spins due to accretion in a gas-rich environment). The spin-aligned circular case is much easier to explore computationally, and we expect current models to be significantly more accurate in that restricted case than for more general precessing-eccentric systems. Our exploratory results will pave the way to an extension to the general case.  

We will, however, include higher harmonics in the signal, as those are crucial in breaking degeneracies in the parameter space (simplifying the waveform to include only the dominant $(2,2)$ mode leads to very challenging parameter estimation due to the complex posterior shapes)~\cite{Marsat:2020rtl}. Since the question of the required harmonic content has been explored in a separate series of papers~\cite{Pitte:2023ltw, Yi:2025pxe, Yi:2026ucv}, here we will simplify the harmonic content to a subset of modes that will be covered by all the waveform models we test, but that will still give us qualitatively correct posteriors:
\begin{align}\label{eq:def_hlm}
	h_{+} - i h_{\times} =& \sum_{\ell} \sum_{m} {}_{-2}Y_{\ell m} (\iota, \varphi) h_{\ell m}\,, \nn\\
	& (\ell,m) \in \; [(2,2), (2,1), (3,3), (4,4)] \,,
\end{align}
where the $m<0$ modes are present implicitly through the relation $h_{\ell,-m} = (-1)^{\ell} h_{\ell m}^{*}$ valid for planar orbits. In making this choice, we exclude harmonics that feature mode-mixing, such as the $(3,2)$ and $(4,3)$, which are interesting on their own as they are require a special treatment in modelling~\cite{Garcia-Quiros:2020qpx, Pompili:2023tna}\footnote{In~\cite{Yi:2025pxe}, we also noted that, in \phenomxhm, the (3,2) mode was challenging the stability of derivatives for the Fisher matrix.}.

We will use two different analysis settings: a Fourier-domain (FD) setting (Secs~\ref{sec:illustration} and~\ref{sec:exploration}), which will allow us to consider the full length of LISA signals, with a relatively low computational cost for templates and likelihoods allowing for a more quantitative exploration; and a time-domain (TD) setting (Sec.~\ref{sec:nr_injections}), where we will focus the analysis on high-mass merger-only signals, which will allow us to use NR waveform as a reference. In both cases, we will need \textit{injections} with reference waveforms that will be treated as the truth ($h_{\rm tr}$ in~\eqref{eq:likelihood_different_wf}), replacing what should be the true GR signals, and \textit{templates} ($h_{\rm m}$ in~\eqref{eq:likelihood_different_wf}) that will be tested for their accuracy.

\subsubsection{Fourier-domain study}\label{subsubsec:waveforms_fd_study}

In our FD study, we will consider masses $M \in [10^{5}, 10^{6}, 10^{7}] \; \Msol$. For our FD injections, we will use
\begin{itemize}
	\item \nrhybsur{}~\cite{Varma:2018mmi}
\end{itemize}
This surrogate model \nrhybsur{}~\cite{Varma:2018mmi} is built on a series of work developing surrogates (or reduced-order models) for NR waveforms~\cite{Field:2013cfa, Blackman:2015pia, Blackman:2017dfb}, where waveforms are decomposed in smooth waveform pieces, a dimensional reduction is applied, interpolation nodes are selected via a greedy algorithm, and quantities at these nodes are fitted via multi-dimensional interpolation across parameter space. \nrhybsur{} is a native time-domain model, built against a set of 104 NR simulations from the \sxs{} collaboration~\cite{SXS_website, Scheel:2025jct} using the code \spec{}~\cite{Pfeiffer:2002wt, Scheel:2008rj, Szilagyi:2009qz}, and further hybridized with \texttt{SEOBv4} inspiral data, extending it in length. Its training data is limited to a mass ratio $q\in [1,8]$ and spin-aligned components $\chi_{1},\chi_{2} \in [-0.8, 0.8]$; we will not consider injections outside of that range. We will need to tranform these injections from the time-domain to the Fourier domain as explained in Sec~\ref{subsubsec:injection_td_fd}.

We will use natively Fourier-domain waveform models as templates, which will all cover the full useful length of the signals:
\begin{itemize}
	\item \seobfiverom{}~\cite{Pompili:2023tna} 
	\item \phenomxhm{}~\cite{Pratten:2020fqn, Garcia-Quiros:2020qpx}
	\item \seobfourrom{}~\cite{Cotesta:2018fcv, Cotesta:2020qhw}
	\item \phenomhm{}~\cite{London:2017bcn}
\end{itemize}
The first two models, \phenomxhm{} and \seobfiverom{}, are the ones that can be considered state-of-the-art (although there have been more recent evolutions for both the phenomenological~\cite{Thompson:2023ase} and and EOB models~\cite{Gamboa:2026jht}, that we do not include here), in that they are used in production (in their precessing extensions) in the LVK context. The two other models, \phenomxhm{} and \seobfiverom{}, are older and in principle less accurate by construction, but they will be included in some results in order to get a sense of the progression between these two generation of models.

\seobfiverom{} and its predecessor \seobfourrom{} are Reduced Order Models (ROM)~\cite{Purrer:2014fza}, a similar procedure to the surrogate construction used for \nrhybsur{}, built directly in the Fourier domain starting form the time-domain Effective-One-Body (EOB) models \seobfive{} and \seobfour{}. They allow for hyrbidization with \texttt{TaylorF2} post-Newtonian data at very low frequencies.

\phenomxhm{} is a phenomenological model built in the Fourier domain, where amplitude and phases incorporate PN data at low frequencies, and are built as piecewise analytical functions whose parameters are fitted to NR data. \phenomhm{} is an older phenomenological model, built as an extension from \phenomd{}~\cite{Husa:2015iqa, Khan:2015jqa} to include higher harmonics; however, the amplitude and phase of these harmonics is obtained by a simple rescaling, and not calibrated in any way to NR data. Because of the way it was built, it is not expected to be similar in accuracy to the other models.

We also performed limited checks with \seobfive{} waveforms for the injections, and \phenomxhm{} waveforms as templates, in our Fourier-domain study reported in Sec.~\ref{sec:exploration}. This test allows to only use native FD waveforms, eliminating possible bugs coming from the TD to FD conversion of the \nrhybsur waveforms, described below in Sec.~\ref{subsubsec:injection_td_fd}.

\subsubsection{Time-domain study}\label{subsubsec:waveforms_td_study}

In our TD study, we will consider short data segments, focusing on the merger, for masses $M \in [10^{6}, 10^{7}] \; \Msol$. This will allow us to use as injections:
\begin{itemize}
	\item NR \sxs{}~\cite{SXS_website, Scheel:2025jct}
\end{itemize}
Those high-resolution NR waveforms are directly taken from the \sxs{} catalogue of simulations, produced with the spectral code \spec{}~\cite{Pfeiffer:2002wt, Scheel:2008rj, Szilagyi:2009qz}, and cover a length of a few thousands $M$ in geometric units.

The templates for this part of the study will be
\begin{itemize}
	\item \nrhybsur{}~\cite{Varma:2018mmi}
\end{itemize}

\nrhybsur{} has been described above; importantly, we will pick NR simulations that were not part of the training set of the surrogate, as described below in Sec.~\ref{subsec:nr_injections_settings}.

\subsection{Simulating LISA signals and noise}\label{subsec:simulating_lisa}

\subsubsection{Basics of the LISA response}\label{subsubsec:response_basics}

The LISA instrument~\cite{LISA:2024hlh} is made of a constellation of three spacecrafts, each sheltering a pair of freely-floating test masses, connected by six laser links. Laser noise is suppressed digitally via Time-Delay Interferometry (TDI), in a careful construction taking into account the asymmetry and time-variation of the pathlengths along each link. As has been done in previous prospective works~\cite{Marsat:2020rtl, Katz:2020hku, Mangiagli:2022niy, Pratten:2023krc}, we will simplify somewhat the instrumental response, following~\cite{Marsat:2020rtl}; in the present article, we are indeed focusing on waveform differences, and the question of the accuracy of the instrumental response itself should be orthogonal to that of the waveform accuracy, provided that the main features of the response are present. We will use both a simple FD response and a simple TD response for constant and equal armlengths, and will make sure that in each case the injections and template use the same version of the response, to avoid any contamination of our comparisons by response differences.

We will only give minimal details here, and we refer the reader to~\cite{Marsat:2020rtl} for complete notations and definitions; the only addition with respect to that reference is the simple TD response that we use alongside the simple FD one. We rely on the \lisabeta{} package~\cite{lisabeta} for the response.

The single-link frequency-shift observables $y_{sr} = (\nu_{r} - \nu_{s})/\nu$, that give the laser frequency shift between the transmitting and receiving spacecrafts $s$, $r$ along the link $l$, can be expressed as~\cite{Estabrook:1975jtn, Rubbo:2003ap, Vallisneri:2004bn}
\begin{align}\label{eq:def_ysr}
	y_{sr}(t) &= \frac{1}{2} \frac{1}{1 - \bm{k}\cdot n_{l}} n_{l} \cdot \left[ h(t_{s}) - h(t_{r}) \right]  \cdot n_{l} \,, \nn\\
	t_{s} &= t - L - \bm{k}\cdot \bm{p}_{s} \,, \quad t_{r} = t - \bm{k}\cdot \bm{p}_{r} \,,
\end{align}
where $n_{l}$ are the unit vectors along the links (from $s$ to $r$), $\bm{p}_{s}$, $\bm{p}_{r}$ are the spacecraft positions, and $\bm{k}$ is the wave vector. We took $c=1$, so the delays are expressed as lengths. $h(t)$ is the gravitational wave as a transverse-traceless matrix, a function of time as measured at the solar system barycenter, which is also the origin of the coordinate system for the $\bm{p}$'s. We use our rigid-equal-armlength approximation, evaluate all geometric quantities at the same time $t$, treat the retardation delay $L=2.5\mathrm{Gm}$ along one arm as constant, and ignore pointing-ahead effects on the link unit vectors (in particular, $n_{l} = - n_{-l}$).

The TDI proceeds by building combinations of the one-arm observables~\eqref{eq:def_ysr} with delays included as integer numbers of light-travel times along the arms, designed to cancel laser noise (among many references, see e.g.~\cite{armstrong1999time, Tinto:1999yr, Dhurandhar:2001tct, Shaddock:2003dj, Tinto:2003vj, Cornish:2003tz, Vallisneri:2005ji, Tinto:2004wu}). This construction allows to suppress laser noise by many orders of magnitude. Successive generations were designed, with TDI ``second-generation'' able to handle a dynamic, rotating and flexing constellation. In the present work, we will treat armlength delays as constant and equal to $L$, which simplifies considerably the structure of the TDI.
With the notation $y_{sr,nL} = y_{sr}(t - nL)$, the first-generation TDI Michelson observable $X$ is expressed as~\cite{Vallisneri:2004bn}
\begin{align}\label{eq:def_TDI1}
	X_{1} &= y_{31} + y_{13,L} + \left( y_{21} + y_{12,L} \right)_{,2L} \nn\\
	& - \left( y_{21} + y_{12,L} \right) - \left( y_{31} + y_{13,L} \right)_{,2L} \,,
\end{align}
with a cyclic permutation for the other observables $Y$, $Z$. The second-generation TDI variables, in our simplified setting, read as
\be\label{eq:def_TDI2}
	X_{2} = X_{1} - X_{1,4L} \,,
\ee
and similarly for $Y_{2},Z_{2}$. We will use the linear combinations $A$, $E$ and $T$~\cite{Prince:2002hp}:
\bsub\label{eq:defAET}
\begin{align}\label{eq:defAET}
	A &= \frac{1}{\sqrt{2}} \left( Z - X \right) \,,\\
	E &= \frac{1}{\sqrt{6}} \left( X - 2Y + Z \right) \,,\\
	T &= \frac{1}{\sqrt{3}} \left( X + Y + Z \right) \,.
\end{align}
\esub
These combinations are noise-independent under the assumptions of equal-armlengths (and equal instrumental noise in every arm), but not for a realistic instrument. In the low-frequency limit, $A$ and $E$ act like two LIGO-like detector channels with rotated pattern functions, while $T$ is suppressed and only starts contributing at high frequencies. In keeping with our intent of simplifying the response to focus on waveform differences, we will only keep $A,E$, treated as independent, and ignore $T$. The likelihood~\eqref{eq:def_likelihood} with two independent channels is then (with $s_{K}$ the signal in the TDI channel $K$)
\be\label{eq:def_likelihood_AE}
	\ln \mathcal{L} (\bm{\theta}) = -\frac{1}{2} \sum_{K=A,E} ( d_{K} - s_{K}(\bm{\theta}) | d_{K} - s_{K}(\bm{\theta}) ) \,.
\ee

An important feature of the LISA response to MBHB signals is the possible presence of sky degeneracies~\cite{Marsat:2020rtl}, that is to say alternate sky positions with a very similar instrumental response, leading to multimodal posteriors. In the LISA frame, where the $x-y$ plane is the plane of the detector at merger (see~\cite{Marsat:2020rtl} for geometric definitions), with $(\lambda_{L}, \beta_{L}, \psi_{L}, \iota)$ the longitude, latitude, polarization, and inclination angle, the relevant transformations are given as a reflection across the LISA plane,
\be\label{eq:jump_beta}
	(\lambda_{L}, \beta_{L}, \psi_{L}, \iota) \rightarrow (\lambda_{L}, -\beta_{L}, \pi -\psi_{L}, \pi - \iota) \,,
\ee
and a longitudinal shift
\be\label{eq:jump_lambda}
	(\lambda_{L},  \psi_{L}) \rightarrow (\lambda_{L} + k\pi/2,  \psi_{L} + k \pi/2) \,, \quad k=0,\dots,3 \,.
\ee
In total, these rules give eight possible degenerate positions.

The degeneracies are only exact in certain limits. The reflection degeneracy is only broken by the LISA motion, while the frequency dependency in the response (finite-armlengths effects) also penalizes the longitudinally shifted positions. As a result, the reflection degeneracy is the most common. Multimodality is most prevalent for short signals, high-mass and high-redshift, with eight-modal degeneracy only happening for very massive systems $M \gtrsim 10^{7} \Msol$. Another possible source of degeneracy breaking would be the relativistic effects in the response derived in~\cite{vanderSteen:2025nxy}, that could be important at high SNR. Degeneracies would also be all but eliminated in the presence of a second space-based instrument taking data simultaneously, like Taiji~\cite{Hu:2017mde} or TainQin~\cite{TianQin:2015yph}.

\subsubsection{Fourier-domain response}\label{subsubsec:fd_response}

For our Fourier-domain response, we apply the formalism of~\cite{Marsat:2018oam} for modulated and delayed signals in the Fourier domain to the simplified LISA response described above, following~\cite{Marsat:2020rtl}.

In our case, the individual harmonics~\eqref{eq:def_hlm} of our spin-aligned circular waveforms have smooth amplitdue and phases, $\tilde{h}_{\ell m} (f) = A_{\ell m} (f) \exp[-i\Psi_{\ell m} (f)]$. In the Fourier transform convention of~\cite{Marsat:2020rtl}, modes with $m>0$ have support for $f>0$. From the Fourier-domain phase, the time-to-frequency relation (different for each harmonic) is derived as
\be\label{eq:deftflm}
	t_{f}^{\ell m} = -\frac{1}{2\pi} \frac{d\Psi_{\ell m}}{df} \,,
\ee
which then enters the FD single-link transfer functions
\begin{align}\label{eq:Gslr}
	\tilde{y}_{sr} (f) &= \sum_{\ell, m} G_{sr}^{\ell m}(f, t_{f}^{\ell m})\tilde{h}_{\ell m} (f)\,, \nn\\
	G_{sr}^{\ell m}(f,t) &= (i \pi f L) \; \mathrm{sinc} \left[ \pi f L\left(1-\bm{k} \cdot n_{l} \right) \right] \nn\\
	& \quad \cdot \exp\left[ i \pi f \left( L + \bm{k} \cdot \left( \bm{p}_{r} + \bm{p}_{s} \right) \right) \right] \; n_{l} \cdot \bm{P}_{\ell m} \cdot n_{l} \,.
\end{align}
Here all geometric vectors are evaluated at $t$, and $\bm{P}_{\ell m}$ is a geometric projection $3\times 3$ matrix (see Eq.~(16) in~\cite{Marsat:2020rtl}).

In the case of constant armlengths, the TDI definitions~\eqref{eq:def_TDI1} and ~\eqref{eq:def_TDI2} have a simple translation, since fixed delays become multiplications in the Fourier domain as e.g.
\be
	\tilde{y}_{sr,nL} (f) = e^{2 i \pi nL f} \tilde{y}_{sr}(f)\,.
\ee
This leads to TDI observables being expressed as combinations of terms like the above, with the two TDI generations being simply related by a frequency-dependent prefactor. In practice, in the Fourier domain we use the ``TDI rescaled'' variables $\tilde{a}, \tilde{e}$, defined in Eq.~(28) in~\cite{Marsat:2020rtl}, where the TDI prefactors are factored out from both the response and noise PSD. In the end, we have TDI transfer functions in the form
\be
	\tilde{a}, \tilde{e} (f) = \sum_{\ell, m} \mathcal{T}_{a,e}^{\ell m}(f, t_{f}^{\ell m}) \tilde{h}_{\ell m} (f) \,.
\ee
We refer to~\cite{Marsat:2020rtl} for full expressions. In practice, we compute the response on a sparse grid of a few hundred frequencies; the FD modes and TDI transfer functions are then interpolated on the grid of frequencies required for the likelihood computation.

\subsubsection{Time-domain response}\label{subsubsec:td_response}

In order to compare \nrhybsur{} to NR injections, we will use a time-domain LISA response, using the same assumptions of a rigid LISA triangle as in the FD case. The fact that the delays are constant and identical in all the terms also brings simplifications in this case. Since delays in time domain are not simply multiplicative, we do not apply any rescaling an simply use TDI2 variables $A_{2}$, $E_{2}$ as expressed from~\eqref{eq:def_TDI1} and ~\eqref{eq:def_TDI2}. The one-arm observables inside~\eqref{eq:def_ysr} feature the polarizations $h_{+}(t)$ and $h_{\times}(t)$. After all combinations of delays are considered, the necessary terms are found to be $h_{+}(t - \bm{k} \cdot \bm{p}_{s} - nL), h_{\times}(t - \bm{k} \cdot \bm{p}_{s} - nL)$ with $n=0,\dots,8$ and $s=1,2,3$ the spacecraft index.

In practice, we generate the waveform modes on a grid of times that is refined near the merger, sum them as in~\eqref{eq:def_hlm} to produce $h_{+},h_{\times}$. We also evaluate the lisa orbit and projections (such as $\bm{k} \cdot \bm{p}_{s}$) one that time grid. This is then re-interpolated using a cubic spline to evaluate the multiple delayed polarizations. The TDI is then computed by combining all the terms in~\eqref{eq:def_ysr}, \eqref{eq:def_TDI1} and ~\eqref{eq:def_TDI2}, and re-interpolated using cubic splines again on the target time grid for the output. 

Finally, after the TDI2 channels $A_{2}$, $E_{2}$ are computed and interpolated on an output vector of times with a fixed sampling interval $dt$, we perform a final Fast Fourier Transform (FFT) to go to the Fourier domain, and apply the Whittle likelihood as given in~\eqref{eq:def_likelihood_AE}.

We do not use here the acceleration of the time-domain response by using a low-frequency approximation in the inspiral that was proposed in~\cite{Valencia:2025pgp}: this provides improved timing for the response generation, but we want here to avoid introducing any other source of systematics.

\subsubsection{Time-domain injections in the Fourier-domain analysis}\label{subsubsec:injection_td_fd}

We choose to us \nrhybsur{} waveforms~\cite{Varma:2018mmi} as reference in our FD study. This waveform model is however natively time-domain, while the analysis will take place in the Fourier domain with natively FD templates. We handle this difference by first taking the Fourier transform of the TD injections, and then using for them the exact same FD response implementation as described in Sec.~\ref{subsubsec:fd_response} above.

In practice, we do a composite Fourier transform, covering the inspiral with a Stationary Phase Approximation (SPA) and the merger part with an FFT. For very long inspirals at $M=10^{5}\Msol$, using a direct FFT is challenged by the necessity to start the time-domain generation before the nominal starting frequency of the analysis: first, because higher harmonics must be started at an earlier time for a given frequency, and second, because unwanted Gibbs oscillations are going to affect the low-frequency part of the signal; starting at a lower frequency to alleviate these issues means starting at much earlier times. In addition, we want to use a high sampling rate, to make sure that the merger is well-represented in the comparison to FD waveform, which we found made memory imprint of full-length signals cumbersome. Higher masses $M=10^{6},10^{7}\Msol$ are easier to work with, but we keep the same injection procedure throughout.

We generate \nrhybsur{} waveforms with an uneven and sparse sampling for the long inspiral. The SPA is then computed (see e.g. II C in~\cite{Marsat:2018oam}) from this data, with derivatives taken from cubic splines. We then re-generate a shorter waveform covering the merger, with a fixed $dt$, and perform an FFT. The two are aligned, eliminating a possible phase shift, and merged together near the start of the frequencies covered by the FFT, using a smooth window function. We checked this procedure on a handful of examples by comparing to a full-FFT treatment and found small residuals.

\subsubsection{Noise model}\label{subsubsec:noise}

In keeping with our focus on waveform differences, we will simplify the instrumental noise and treat is as stationary and Gaussian, independent across the three channels $A,E,T$. We will use the \scird{} noise model for the PSD~\cite{LISA:SciRDv1}, with a white-dwarf foreground included, estimated using the model of~\cite{Karnesis:2021tsh} for a 4-years LISA mission. As explained above, for the FD analysis, we use the TDI-rescaled channels $a,e$; the noise PSD is rescaled accordingly, see Eq.~(33) in~\cite{Marsat:2020rtl}. In the TD analysis, we use the TDI2 channels $A_{2},E_{2}$; in that case the response and PSD both go through zero-crossings at integer fractions of the armlength crossing frequency $f^{*} = 1/L$, starting at $f = 29 \mathrm{mHz}$. We impose a minimum floor on the PSD, avoiding $0/0$ situations in the overlaps~\eqref{eq:def_innerproduct}.

We will set the noise realization to zero in all our parameter estimation runs, again in order to focus on waveform differences. All signals are isolated in the datastream.

\subsection{Parameter estimation methods}\label{subsec:pe_methods}

\subsubsection{Likelihood implementation}\label{subsubsec:likelihood_implementation}

The likelihood at the core of our parameter estimation runs is the Whittle likelihood~\eqref{eq:def_likelihood_AE}, with the inner product~\eqref{eq:def_innerproduct}, for two independent TDI channels. In the FD analysis, we use the rescaled variables $a,e$, while in the TD analysis we use the TDI2 variables $A_{2},E_{2}$; the PSD to be used is adjusted accordingly.

As we are concerned with the effect of small waveform differences at large SNR, we favor robustness over speed. We do not use the Fresnel-based overlaps described in~\cite{Marsat:2020rtl}, that would be applicable in zero-noise, as. We also do not use the heterodyned likelihood~\cite{Cornish:2021lje, Katz:2020hku}, since it inherently loses accuracy away from a reference waveform, which would need to be thoroughly checked in presence of waveform systematics. Instead, for our FD analysis we use a direct discretization of the integral in~\eqref{eq:def_innerproduct}, using a non-uniform frequency grid.

Indeed, the Nyquist frequency interval imposed by the total length of the waveform $df=1/T$ would result in an unnecessarily fine sampling for the merger part at high frequencies, where the waveform is in fact slowly varying as a function of $f$. We use a varying frequency sampling interval in the inspiral, followed by a log-spaced sampling at high frequencies. This is the same grid that is used in \lisabeta{} for the computation of Fisher matrices.

For our TD analysis, since the time segments are short and we are doing an FFT anyway, we use the Whittle likelihood using directly the data on the FFT grid of frequencies.  

\subsubsection{Bayesian parameter estimation}\label{subsubsec:bayesian_pe}

Our main tool for exploring systematics is Bayesian Parameter Estimation (PE) using the likelihood~\eqref{eq:likelihood_different_wf}, with a reference waveform treated as the true signal, and templates that incorporate waveform inaccuracies. Although biases are given as the SNR-independent result of an optimization problem, performing a full PE run allows to extract max-likelihood parameters as very close to the best-fit ones, and also gives the extent of the posterior distribution, showing whether that bias is significant at a given SNR. The stochastic nature of the sampling algorithm allows for some level of parameter space exploration, avoiding getting stuck in local extrema, and exploring the known mulitmodality in the sky that is important for LISA. We use the PE tools implemented within the \lisabeta{} package~\cite{lisabeta}.

The base sampler that we use is \texttt{ptemcee}~\cite{Vousden:2016eeu}, an evolution of the ensemble-sampler \texttt{emcee}{}~\cite{Goodman:2010dyf, Foreman-Mackey:2012any}, which implements an adaptive parallel tempering. In addition, \lisabeta{} adds alternative proposals for the jumps in parameter space corresponding to~\eqref{eq:jump_beta} and~\eqref{eq:jump_lambda}. In parallel tempering, multiple chains are evolved in a generalization of Metropolis-Hastings, with each chain sampling for the tempered likelihood
\be
	\mathcal{L}_{T} (\bm{\theta}) = \mathcal{L}(\bm{\theta})^{1/T}
\ee
with $T$ the temperature. The cold chain at $T=1$ produces samples from the original posterior, while hot chains see a flattened landscape of likelihood.

Parallel tempering is crucial in our case, as the exchange of information with high-temperature chains allows the sampler to effectively explore a broad region of parameter space, while cold chains see a narrow part of it: in the high SNR regime of LISA, every local peak of the likelihood becomes very sharp. We found in general that ensuring convergence is challenging in presence of biases; we do not know in advance where the true maximum of the posterior distribution lies, and it is difficult to exclude the possibility that the sampler is stuck in a local maximum (diagnostics such as the autocorrelation length of the chains do not capture this).

For high-SNR runs, the range of temperatures needed would be large: if we want the hottest chain to see an effective SNR $\rho_{T}$, since the likelihood is quadratic in the signals, the needed temperature would be $\rho^{2} / \rho^{2}_{T}$ where $\rho$ is the true SNR. In practice, rather than running a large number of temperatures for a large number of iterations, we divide the PE run in blocks, each with a minimal $T_{\rm block}$ and just a few hotter temperatures, decreasing $T_{\rm block}$ down to $T=1$ for the final block. More intuitively, this is equivalent to placing the source at high redshift first, and then sequentially increasing the SNR by decreasing the redshift down to the target, $z=1$ in our case.

The PE runs are not initialized from the full physical prior; instead, we draw initial samples from the Fisher matrix, always computed with \phenomxhm, and rescaled to correspond to the same effective initial SNR of 50. We expect that, for initialization, the Fisher matrix only needs to represent vaguely the relevant parameter range; the resulting region of initialization, with the SNR rescaled to 50, the initializatoin region is considerably larger than the relevant part of parameter at $z=1$. The parameters $(\Delta t, \varphi, \psi_{L})$ are always randomized at initialization, uniformly in $([-1000, 1000]\mathrm{s}, [-\pi,\pi], [0,\pi])$, to allow for differences in conventions across waveforms. When starting a new block, we reuse the samples from the previous block for initialization.

\subsubsection{Cutler-Vallisneri biases and likelihood optimization}\label{subsubsec:cv_nm}

Alongside Bayesian parameter estimation, we will also perform a few tests with alternative methods for determining the parameter biases. The first is the Cutler-Vallisneri approach described in Sec.~\ref{subsec:biases}, which we only apply in the FD setting. The waveforms and their derivatives are evaluated on a fixed adaptive frequency grid, with unequal sampling in the inspiral and logarithmic sampling for the merger and ringdown. We will compute the CV bias starting from the different degenerate sky positions when multimodality is present in the posterior.

The second approach is a direct likelihood optimization with the Nelder-Mead algorithm (as implemented in \texttt{scipy}~\cite{Gao:2012guu}). Here, In practice, we implement a slightly more naive version of what was done in~\cite{Yi:2025pxe, Yi:2026ucv}: we scale all parameters to their Fisher-estimated 1$\sigma$ uncertainties, scatter the initialization points by the same Fisher covariance, and initialize the simplex with a 2$\sigma$ size in each direction. After completion, we restart the run once from the best point found. In addition, we do four independent runs and keep the best result. In order to deal with the multimodality in the posterior, we will simply initialize the optimization from the known degenerate points in parameter space.

\section{An illustration of systematic biases}\label{sec:illustration}

\subsection{Analysis settings}\label{subsec:illustration_settings}

We start the exposition of our results by investigating in details an example system, that will allow us to illustrate the possible outcomes of a LISA MBHB analysis in presence of waveform errors. We pick a system with a moderate mass ratio $q=4$, and moderate spins $\chi_{1}=\chi_{2}=0.5$. The angles are chosen to be representative: the inclination at $\iota=\pi/3$ and the LISA-frame latitude $\beta_{L}=\pi/6$ are the (one-sided) median values. At $z=1$, the SNRs at $M=[10^{5}, 10^{6}, 10^{7}]\Msol$ are $[324, 1953, 3912]$ respectively. These SNR values are computed with \phenomxhm{}, there is little variation in the SNR itself across waveform models.

As discussed in Sec.~\ref{subsubsec:bayesian_pe}, we run the parameter estimation in successive tempered blocks, effectively starting from a high redshift and iterating down to $z=1$. In that case, we choose to scale the SNR, or distance, by factors of 2; the corresponding redshifts are listed in Figs~\ref{fig:contour_pe_good}, \ref{fig:contour_pe_bad} and~\ref{fig:contour_pe_ugly}. Importantly, we choose a fixed target redshift $z=1$, not a fixed SNR; the SNR at $M=10^{5}\Msol$ is much lower than in the other cases, which is important to remember when comparing the results at different masses.
We use a large number of iterations in each block, $[12000, 8000, 8000, 8000, 8000, 8000]$, 64 walkers and 4 temperatures, with a maximal temperature of 100 relative to the block temperature.

The injection is done with \nrhybsur{}, with the treatment of Sec.~\ref{subsubsec:injection_td_fd}. For our qualitative illustration, we choose the waveform model \phenomxhm{} as a template.

\subsection{Biased posteriors and sky multimodality}\label{subsec:illustration_biases}

\begin{figure*}[t]
         \centering
         \includegraphics[width=0.99\textwidth]{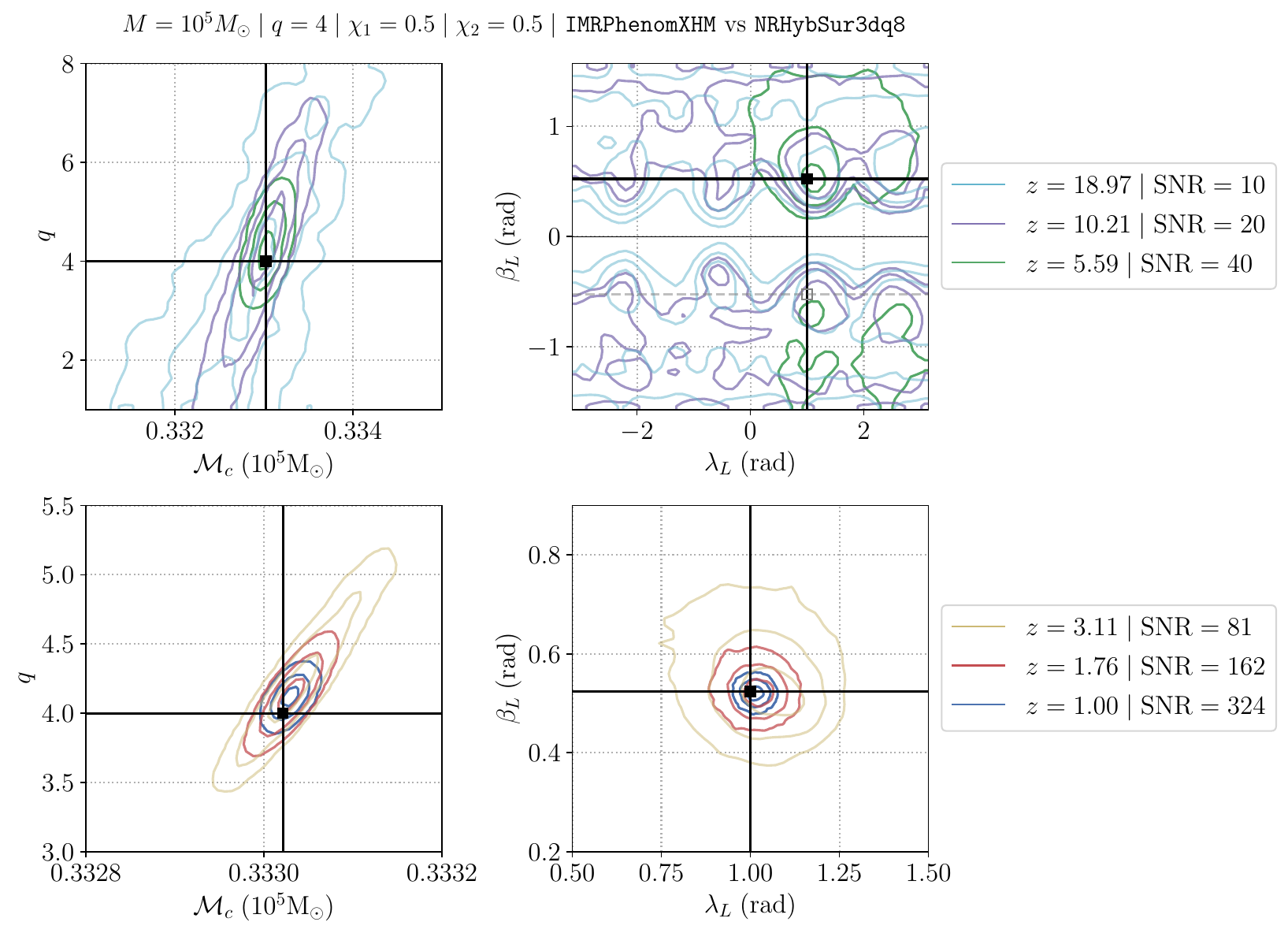}
   \caption{Example of Bayesian contours for the source described in Sec.~\ref{subsec:illustration_settings}, using \phenomxhm{} templates against \nrhybsur{} injections in the settings described in Sec.~\ref{subsec:illustration_settings}. The left panels show the parameters $(\Mchirp, q)$ adn the right panels the LISA-frame sky position $(\lambda_{L}, \beta_{L})$. The two rows show the contours for different redshifts and SNRs in our successive runs.The black cross is the true value of the injected parameters, and the grey square is the reflected sky position given by~\eqref{eq:jump_beta}. The total mass is $M=10^{5}\Msol$.}
   \label{fig:contour_pe_good}
\end{figure*}

\begin{figure*}[t]
         \centering
         \includegraphics[width=0.99\textwidth]{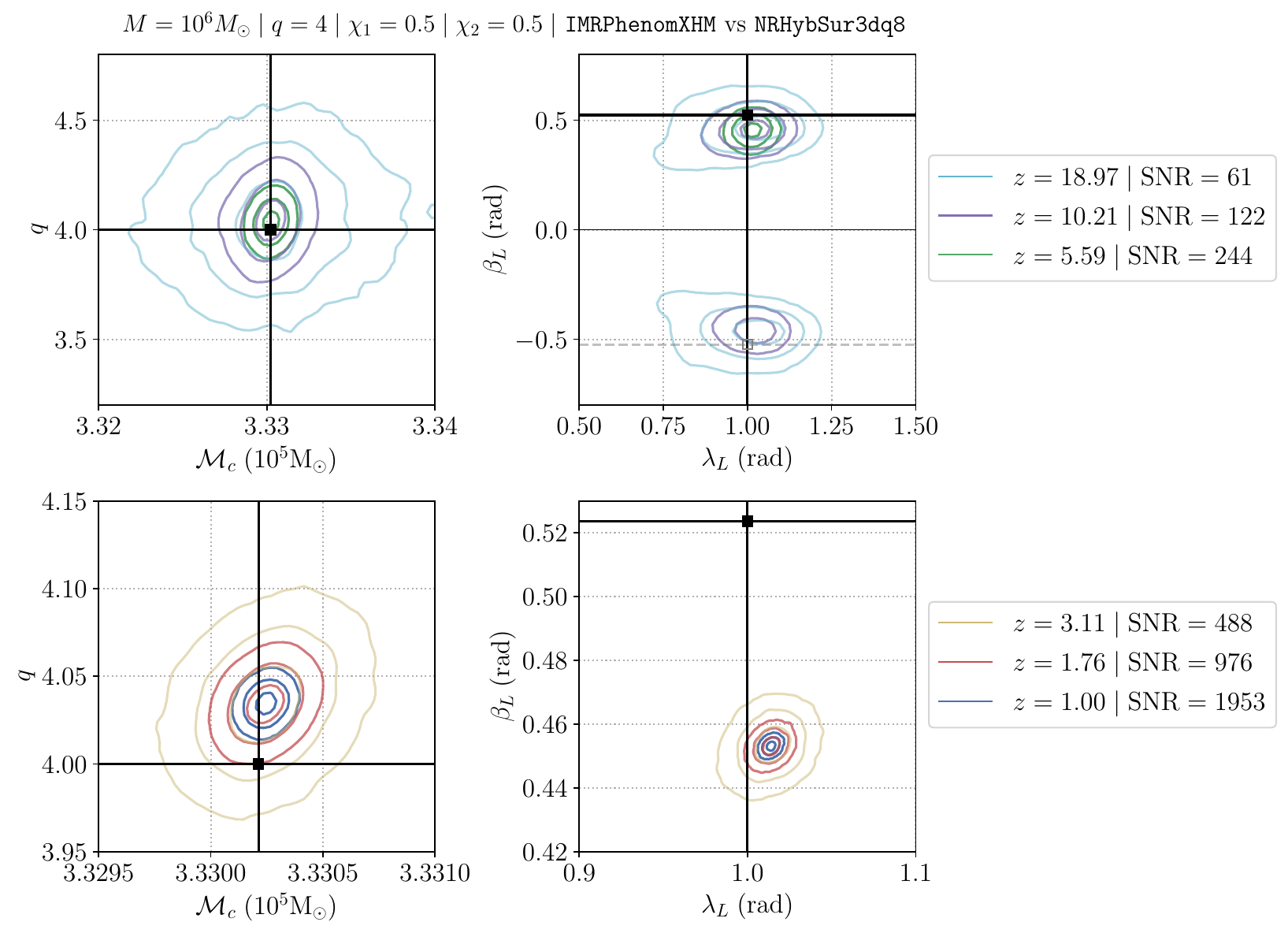}
   \caption{Identical to Fig.~\ref{fig:contour_pe_good}, but with $M=10^{6}\Msol$.}
   \label{fig:contour_pe_bad}
\end{figure*}

\begin{figure*}[t]
         \centering
         \includegraphics[width=0.99\textwidth]{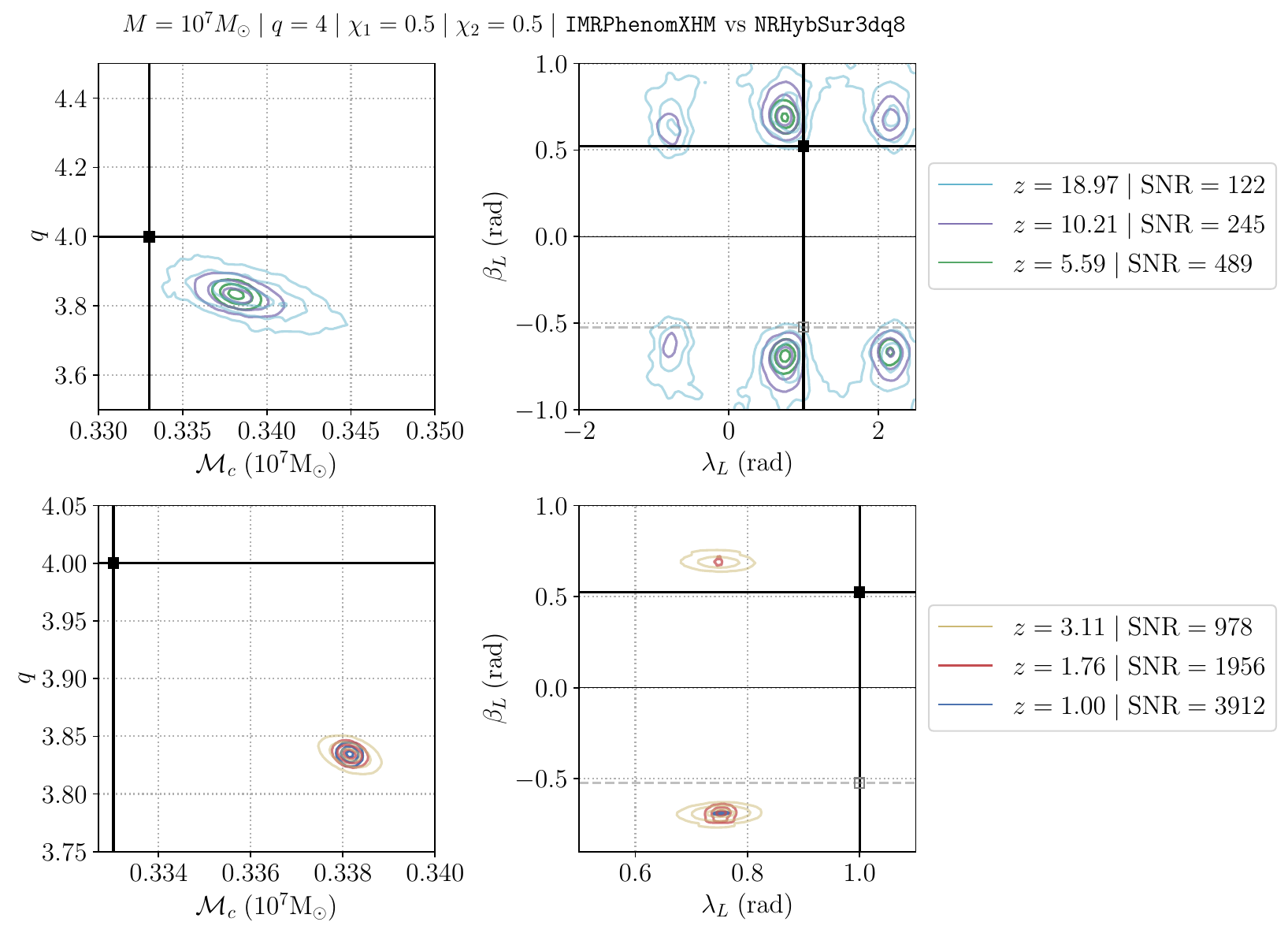}
   \caption{Identical to Fig.~\ref{fig:contour_pe_good}, but with $M=10^{7}\Msol$.}
   \label{fig:contour_pe_ugly}
\end{figure*}

\begin{figure}[t]
         \centering
         \includegraphics[width=0.35\textwidth]{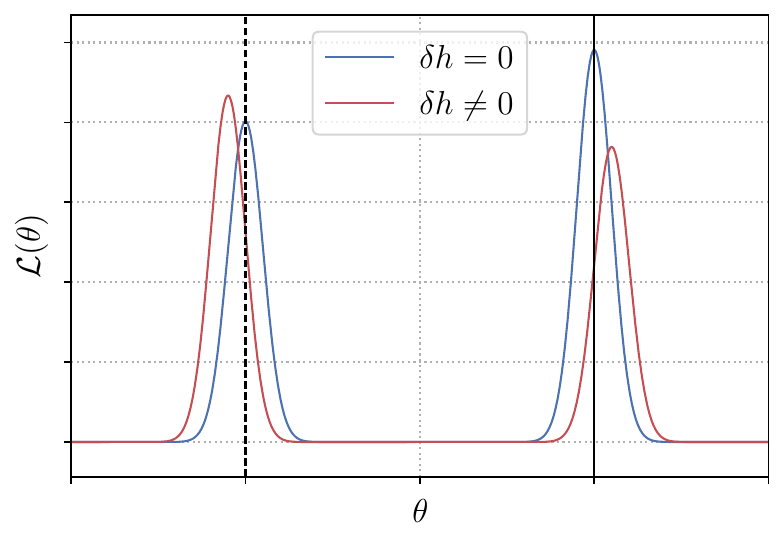}
   \caption{Schematic representation of the interplay between waveform systematics and multimodality, with a primary and secondary modes as the full and dashed vertical lines. The blue and red curves represent the likelihood in the absence and in the presence of waveform errors; red shows shifted peaks but also a reversal of the hierarchy between modes. Posteriors can end up peaked on the wrong mode, sometimes in situations where it was penalized enough to not be present in the original blue case (and was invisible to a sampler).}
   \label{fig:drawing_multimodality}
\end{figure}

Figures~\ref{fig:contour_pe_good}, \ref{fig:contour_pe_bad} and \ref{fig:contour_pe_ugly} show example contours of the posteriors obtained for $M=[10^{5}, 10^{6}, 10^{7}] \Msol$. As the scale of uncertainties changes strongly, we separate the series of blocks/redshifts in two halves; the top and bottom row show different values of $z$ and therefore SNR with different colors, with the contours for the 2-dimensional  1,2,3$\sigma$-levels drawn. Rather than showing full corner plots, we show only the pairs of parameters $(\mathcal{M}_{c}, q)$ to represent intrinsic parameters, and the LISA-frame sky position $(\lambda_{L}, \beta_{L})$ to represent extrinsic parameters. We recall that, according to the mismatch criterion~\eqref{eq:mismatch_criterion}, the requirement on the mismatch to be achieved by the waveform model scales quadratically with SNR, so our series of redshift values covers a very large range of difficulty.

Figure~\ref{fig:contour_pe_good} is an example of a ``good'' case. As we increase the SNR, the contours shrink. At $z=1$, we arrive at unimodal posteriors that are still compatible with the true value of the parameters, although not completely centered. This indicates that the agreement between \phenomxhm{} and \nrhybsur{} for this system is nearly good enough.

Figure~\ref{fig:contour_pe_bad} is an example of a ``bad'' case. Starting from an SNR of 976 at $z=1.76$, the true parameters start to lie at the edge of the biased posterior, and this bias translates into a shift of multiple $\sigma$ at $z=1$. The situation for the sky position is worse: already at $z=3.11$ with $\mathrm{SNR}=488$, the bias becomes significant, particularly for $\beta_{L}$. As we increase the SNR, the sky multimodality is resolved, and the final posterior ends in the right octant of the sky despite the significant bias.

Figure~\ref{fig:contour_pe_ugly} is an example of an ``ugly'' case. Here, the biases are far more important in the intrinsic parameters, already at the highest redshift $z=19$ with $\SNR=122$; the true sky position is already almost excluded by the posterior at this redshift. Scaling up the SNR, the bias becomes very significant. Importantly, we find that the sky degeneracy starts to break at $z=3.11$, $\SNR=978$, to become completely broken at $z=1$, $\SNR=3912$, but on the wrong side of the sky, as indicated by the grey square that represents the reflected sky position~\eqref{eq:jump_beta}; the final posterior is also shifted with respect to that reflected sky mode.

An intuitive explanation of this occurence is given by the drawing in Fig.~\ref{fig:drawing_multimodality}: the blue and red curves stand for the likelihood profile without and with waveform errors, in the presence of bimodality. In the red case, not only are the peaks shifted with respect to the truth and the transformed truth, in a direction that might differ on the two modes, the hierarchy between them is also reversed, to the point where the likelihood would peak on the secondary. Importantly, if we had explored the measurement capabilities of LISA at low redshift $z<3$, we would have concluded that the posteriors for these MBHBs are not multimodal; the weak effects in the response that distinguish between the sky modes~\cite{Marsat:2020rtl} are enough to separate the two blue peaks in Fig.~\ref{fig:drawing_multimodality}, so that the secondary one remains invisible. The sky degeneracies come back into play because of the presence of waveform errors.

Needless to say, these important biases in the sky position, and possibly wrong sky mode selection, would be problematic when looking for EM counterparts, particularly for the golden events in the tail of the high SNR which are the ones having a good localization. By contrast, biases in the masses and spins might have less impact astrophysically.

\subsection{Waveform residuals and mismatches}\label{subsec:illustration_residuals}

\begin{figure*}[t]
         \centering
         \includegraphics[width=0.99\textwidth]{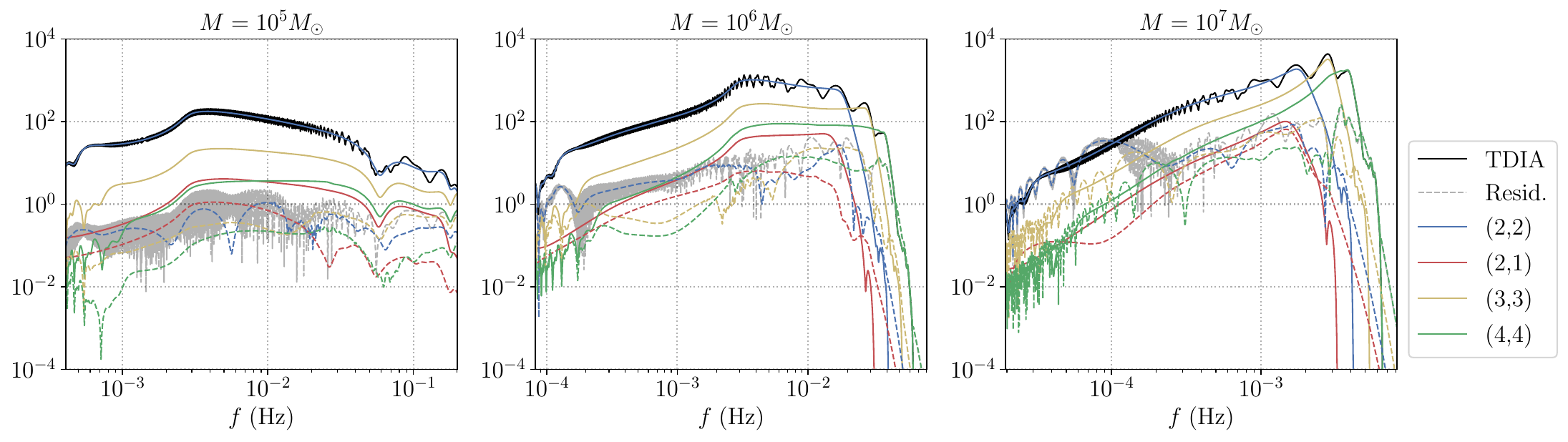}
   \caption{Residuals left by the waveform inaccuracy, for our example system in the FD setting. Injections are \nrhybsur{}, templates are \phenomxhm{} evaluated at the best-fit parameters $\bm{\theta}_{\rm bf}$, for $M=[10^{5},10^{6},10^{7}]\Msol$ in the three panels. We show the TDI signal in the A channel, noise-weighted according to~\eqref{eq:def_noise_weighting} (we only show TDIA, TDIE being similar). The full black line shows the TDI signal, and the dashed grey is the residual. Colored lines show the same signals and residuals decomposed in different $(\ell,m)$ harmonics.}
   \label{fig:fd_residuals}
\end{figure*}

In order to better visualize the morphology of waveform errors, we represent noise-weighted waveform residuals in Fig.~\ref{fig:fd_residuals}. Since we can rewrite the overlap~\eqref{eq:def_innerproduct} for any signal or residual $s$ as
\be\label{eq:def_noise_weighting}
	( s | s ) = 4 \int_{f>0} \frac{df}{S_{n}(f)} |\tilde{s}(f)|^{2} = \int_{f>0} d \ln f \, \left[ 2\sqrt{\frac{f}{S_{n}(f)}} |\tilde{s} (f)| \right]^{2} \,,
\ee
we represent $2 \sqrt{f/S_{n}(f)} |\tilde{s}(f)|$ instead of whatever variables were used in the analysis (TDI-rescaled variables $a,e$, TDI2 variables $A_{2},E_{2}$ in the time-domain study). These noise-weighted variables erase the arbitrariness of the choice of TDI generation, and give a better visualization of which part of the frequency range contribute most to the SNR. As we will see, the bucket-shape sensitivity of LISA emphasizes very differently the inspiral, merger or ringdown depending on the total mass.

For each of the masses $M=[10^{5},10^{6},10^{7}]\Msol$, we plot  in black the TDI data generated with the reference waveforms \nrhybsur{}, and the residual obtained with the waveform \phenomxhm{} at the best-fit parameters $\bm{\theta}_{\rm bf}$ in dashed grey. We also show in colors the contributions of the individuals $(\ell,m)$ modes to the full TDI signal, with the colored dashed for the mode-by-mode residual. We only show the channel $A$ since $E$ is similar.

We see that changing the total mass has a strong influence on the overall tilt of the noise-weighted signal: at $M=10^{5}\Msol$, the inspiral and late inspiral dominate, while the ringdown itself is almost out-of-band already, and higher harmonics remain subdominant throughout. For $M=10^{7}\Msol$, the merger and ringdown dominate the SNR completely, and higher harmonics are strongly emphasized. At $M=10^{5}\Msol$, the situation is intermediate between these two extremes.

The structure of the residuals themselves is also interesting. The $M=10^{5}\Msol$ case is rather featureless, with the hierarchy of the higher harmonics also conserved for the residuals. In the $M=10^{7}\Msol$ case, we can see that different harmonics contribute differently to the total residual: at high frequencies, the mode $(4,4)$ dominates the local SNR and the residuals. We can have the intuition that the sampler adjusts parameters to match the very high frequency content, while allowing for a dephasing in the inspiral; indeed, we see that the residuals in the inspiral are essentially $100\%$, but in a region that contributes little to the overall SNR. All peak residuals are always a small fraction, $10^{-3}-10^{-1}$, of the amplitude of the harmonics in the reference waveform (with the exception of the $(2,1)$ mode at $M=10^{7}\Msol$, but this mode remains subdominant).

\subsection{Simplified estimation of the biases}\label{subsec:illustration_cv_nm}

\begin{figure*}[t]
         \centering
         \includegraphics[width=0.49\textwidth]{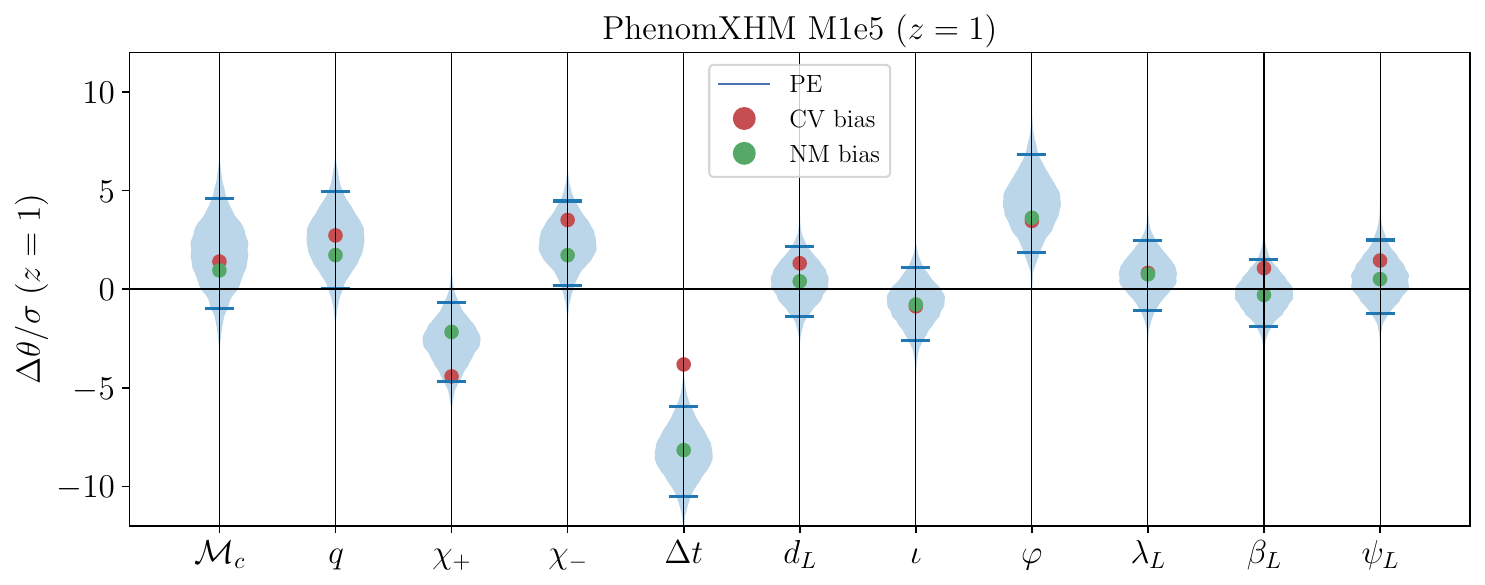}
         \includegraphics[width=0.49\textwidth]{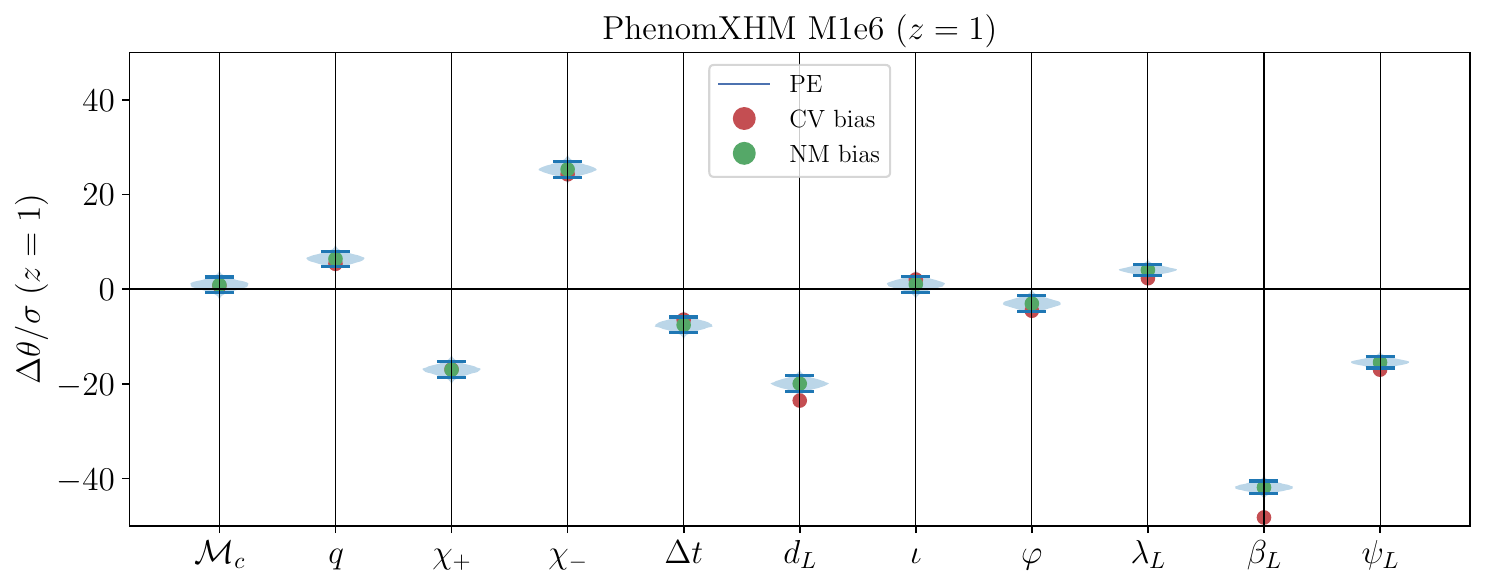}
         \includegraphics[width=0.49\textwidth]{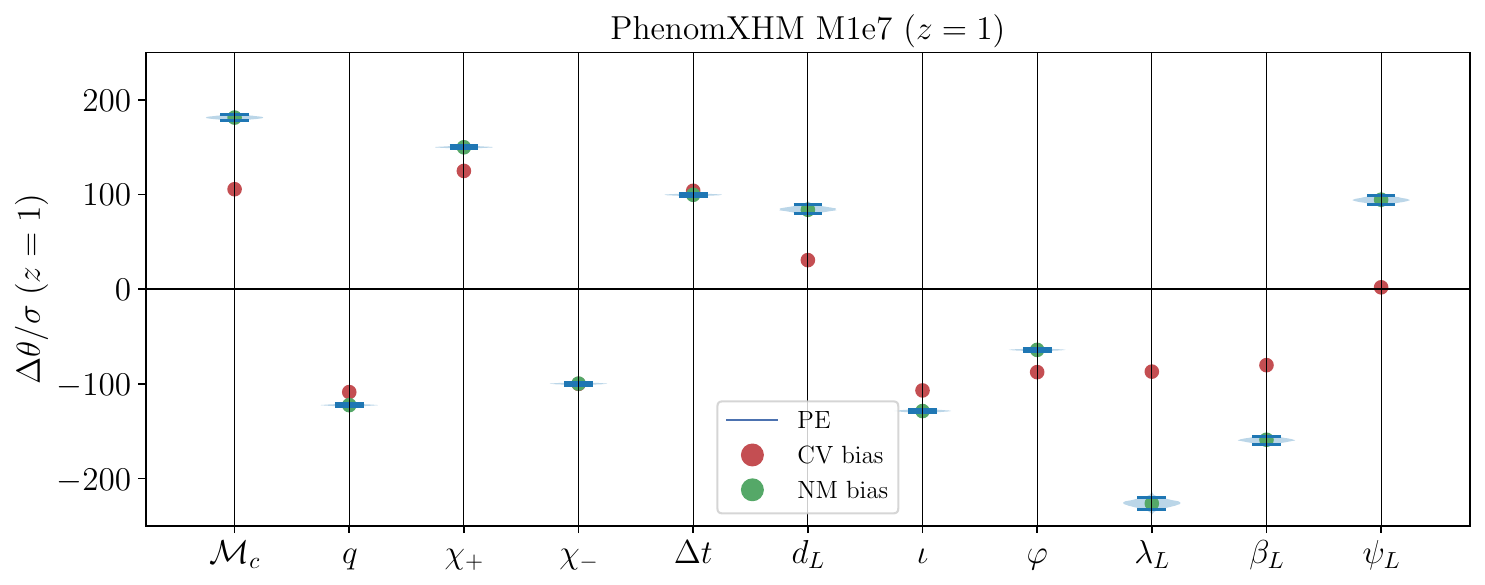}
   \caption{PE biases and estimated biases: we show the 1D marginal posteriors from PE (in blue), the Cutler-Vallisneri estimation of the biases (in red), and the direct optimization Nelder-Mead biases (in green). See Sec.~\ref{subsubsec:cv_nm} for a description of CV and NM biases. The three panels correspond to the total masses $M=[10^{5}, 10^{6}, 10^{7}] \Msol$. Templates are \phenomxhm{} and injections are \nrhybsur{}.}
   \label{fig:cv_nm_violin}
\end{figure*}

As we discussed in Sec.~\ref{subsec:biases}, while Bayesian parameter estimation gives use the complete information about the effect of waveform errors, it is quite costly. As simplified estimation of the bias, the Cutler-Vallisneri approach, is derived in the linearized-signal approximation and only requires to compute local signal derivatves as in the Fisher matrix computation. Yet another approach consists in treating the determination of the bias as a generic optimization problem. For the latter approach, we use a multiple-tries Nelder-Mead optimization, as detailed in Sec.~\ref{subsubsec:cv_nm}. We illustrate these alternatives routes to the computation of biases with the same system and PE run as in Sec~\ref{subsec:illustration_biases} above. The results are shown in Fig.~\ref{fig:cv_nm_violin}, with violin plots representing marginal 1D distributions as shifts from the injected parameters in units of the statistical uncertainty, $\Delta \theta/\sigma(\theta)$. The dots show the results of the Cutler-Vallisneri (CV) bias estimate and of the Nelder-Mead (NM) direct likelihood optimization.

In order to take care of the multimodality~\eqref{eq:jump_lambda} and~\eqref{eq:jump_beta}:
\begin{itemize}
	\item the bias shown in the violin plot is measured with respect to the max-likelihood sky mode, transforming the injected parameters;
	\item the CV bias is computed starting from that transformed sky position;
	\item the NM bias is seeded starting from the transformed sky position.
\end{itemize}
In our example, this means that we have to perform those parameter shifts for the $M=10^{7}\Msol$ case.

Fig.~\ref{fig:cv_nm_violin} shows that the CV bias, while quite good at $M=10^{5}\Msol$ and $M=10^{6}\Msol$, starts loosing accuracy at $M=10^{7}\Msol$: the sign of the bias is mostly correct, but not its amplitude; we note that angular parameters happen to have worse CV bias estimations than intrinsic parameters, with the exception of $\chi_{-}$, which is wrongly estimated. We find good results in our example for the NM bias, which finds the right optimum multiple $\sigma$ away from the injection.

We note that, although this example would seem to indicate that the Nelder-Mead optimization, we should keep in mind that it is still vulnerable to finding local maxima in the likelihood, as not all multimodality is of the predictable, analytic kind given by the sky jumps~\eqref{eq:jump_lambda} and~\eqref{eq:jump_beta}. We did not find that CV and not even NM were always working in our limited explorations.

In particular, when trying the same system with \seobfive{} as a waveform template, we found larger biases in parameter estimation, but we also found that Cutler-Vallisneri biases were more inaccurate, and that in addition Nelder-Mead biases were unable to find the true peak of the likelihood. NM runs were also disagreeing between their repeated tries. This might be due to a difference in smoothness of the waveform model itself across parameter space, and we leave a more complete investigation for future work.

\section{Exploration of biases across parameter space}\label{sec:exploration}

\begin{figure*}[t]
         \centering
         \includegraphics[width=0.99\textwidth]{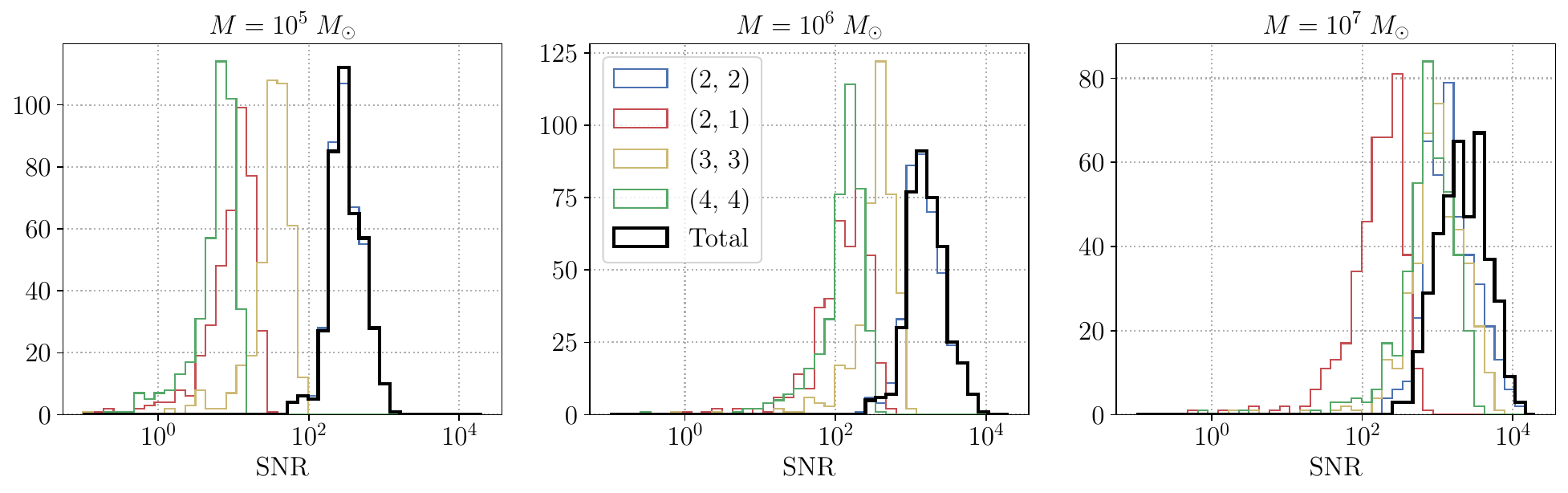}
   \caption{Histogram of the total SNR in the TDI channels $A,E$, in black, for the injections in our set of 240 MBHBs, with $M=[10^{5},10^{6},10^{7}]\Msol$ in the three panels. Individual harmonic SNRs for the modes $[(2,2), (2,1), (3,3), (4,4)]$ are shown in colors.}
   \label{fig:set_snr}
\end{figure*}

\begin{figure*}[t]
         \centering
         \includegraphics[width=0.99\textwidth]{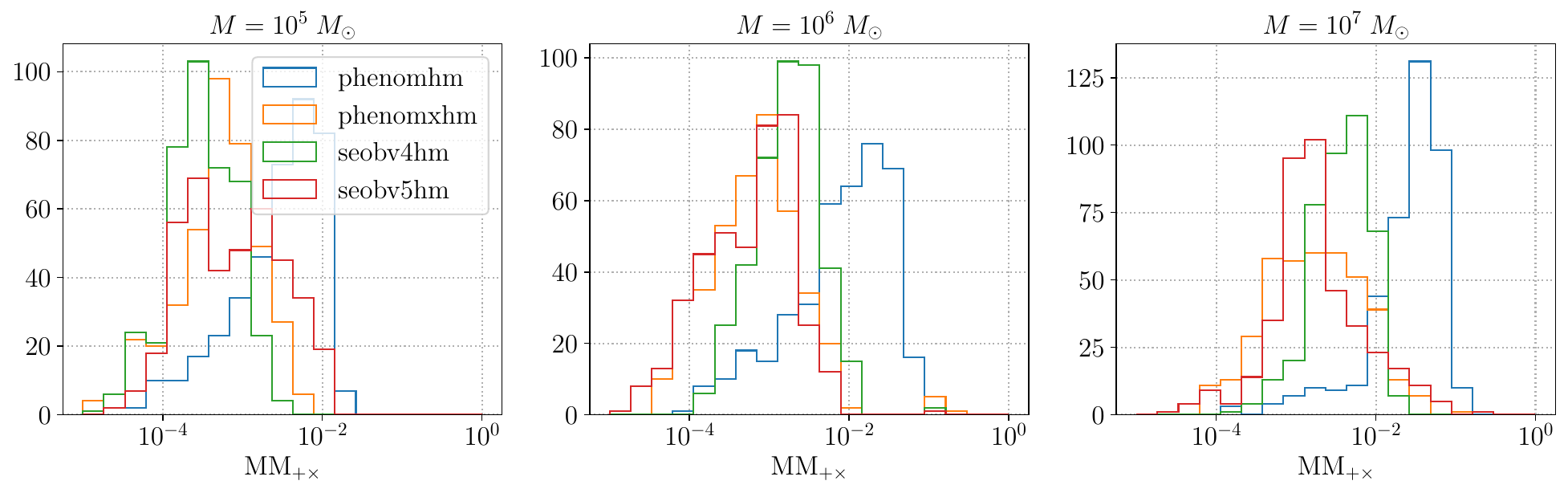}
   \caption{Histogram of the mismatches computed across our set of 240 MBHBs according to~\eqref{eq:result_match_pluscross}, comparing the templates \phenomxhm{}, \seobfive{}, \seobfour{} and \phenomhm{} to the \nrhybsur{} injections taken as reference. The three panels show the result for $M=[10^{5},10^{6},10^{7}]\Msol$.}
   \label{fig:set_mismatch}
\end{figure*}

\subsection{Analysis settings}\label{subsec:exploration_settings}

In order to get a more quantitative sense of the importance of waveform errors across parameter space, we repeat the analysis of Sec.~\ref{subsec:illustration_biases} in an automated way for a set of $N=240$ configurations for each value of the total mass, with their physical parameters randomized. Namely, our set of simulations is built as follows:
\begin{itemize}
	\item results will be presented for the reference redshift $z=1$
	\item the detector-frame total mass is discretized as before as $M=[10^{5},10^{6},10^{7}]\Msol$
	\item the mass ratio is uniformly distributed, $q \sim \mathcal{U}[1,8]$
	\item the aligned spin components are uniformly distributed, $\chi_{1},\chi_{2} \sim \mathcal{U}[-0.8,0.8]$
	\item all orientation angles such as the inclination $\iota$, the sky position $(\lambda_{L}, \psi_{L})$, the observer azimuthal phase $\varphi$ and the polarization angle $\psi_{L}$ are randomized assuming isotropy
	\item the time of merger is kept fixed, at $t=0$ in the conventions of the \lisabeta{} orbits, as orientations are already randomized; the signals are not cut in time but at a given starting frequency.
\end{itemize}

The limits of $q \leq 8$ and $|\chi_{1,2}| \leq 0.8$ correspond to the nominal training range of \nrhybsur{}~\cite{Varma:2018mmi}. This model is able in principle to extrapolate meaningfully beyond that training range, but we did not want to consider this extension as part of the reference model. Importantly, this range means that we do not include near-extremal spins in our test dataset. This limit is however important for waveform modelling, as this region of parameter space is known to be more challenging to model and has played an important role in driving the development of the latest waveform models.

All injections are generated with \nrhybsur{}, using the procedure described in Sec.~\ref{subsubsec:injection_td_fd} to produce Fourier-domain data. For the parameter estimation runs, we apply a different tempering plan than in Sec~\ref{subsec:illustration_settings}: since we are primarily concerned with locating the max-ilkelihood parameters, we keep less steps in each of the successive blocks: the number of iterations is $[5000, 1000, 1000, 1000, 1000, 1000]$. Because each system has a different SNR, we tailor the tempering plan to each system by setting the first temperature so that the effective SNR is $\rho_{\rm eff} = 50$, and logarithmically spacing each block temperatures down to $T=1$ for the reference $z=1$ results.

Histograms for the resulting SNR values at the reference redshift $z=1$ are shown in Fig.~\ref{fig:set_snr}, each panel corresponding to a different total mass $M=[10^{5},10^{6},10^{7}]\Msol$. For simplicity, these SNRs were computed with the \phenomxhm{} model, as we expect that the choice of waveform model should have very little effect on the value of the SNR itself. In order to illustrate the change in hierarchy of the higher harmonics as we vary the total mass, the colored histograms show the contribution of each harmonic, computed as $\sqrt{\sum_{K=a,e} (s_{K}^{\ell m} | s_{K}^{\ell m})}$. SNRs add in quadrature, but the total $\SNR^{2}$ is not the sum of these individual mode squared SNRs, because cross-terms between different harmonics are not negligible near merger (see~\cite{Marsat:2020rtl, Pitte:2023ltw, Yi:2025pxe, Yi:2026ucv}), and can have either sign, contributing positively or negatively to the total SNR. These quantities give nevertheless a good idea of the importance of each harmonic.

We can see that, with our choice of fixing a reference redshift $z=1$, the levels of SNRs change significantly in the three mass cases: from a few hundred for $M=10^{5}\Msol$ to a few thousands for $M=10^{6}\Msol$ and $M=10^{7}\Msol$. The hierarchy of harmonics is strongly mass-dependent, with the $(2,2)$-mode dominating clearly at $M=10^{5}\Msol$, while at $M=10^{7}\Msol$ other harmonics are almost as important.

\subsection{Mismatches}\label{subsec:exploration_mismatches}

We first compute mismatches across our set of waveforms, by comparing the templates \phenomxhm{}, \seobfive{}, \seobfour{} and \phenomhm{} to the \nrhybsur{} injections. The mismatch used here is the $+\times$-mismatch based on both GW polarizations; see App.~\ref{app:mismatch_definition} for precise definitions. The PSD used is the LISA sky-averaged sensitivity based on the requirements \scird~\cite{LISA:SciRDv1, Babak:2021mhe}. We recall that the mismatch is a pointwise waveform error measure that is normalized, erasing SNR differences.

We observe that the chronology of the waveform models is apparent. The model \phenomhm{} is the oldest, was built using a phenomenological prescription, and we can see that it is noticeably worse in terms of mismatches. From there, \seobfour{} appears as intermediate, in-between the oldest and newest models. \phenomxhm{}, \seobfive{}, contemporary and state-of-the art, give quite comparable mismatches, with only some difference in the spread of their distributions. We also see that total mass has a strong influence: the mismatches are noticeably worse for all models at $M=10^{7}\Msol$. However, we find that mismatches at $M=10^{5}\Msol$ and $M=10^{6}\Msol$ are in fact comparable, despite Fig.~\ref{fig:fd_residuals} showing that the LISA noise PSD emphasizes different parts of the signal in that case.

For the best models included in this test, \phenomhm{} and \seobfive{}, compared to \nrhybsur{}, the range of mismatches is $10^{-4}-10^{-2}$ at $M=10^{5}\Msol$ and $M=10^{6}\Msol$; while at $M=10^{7}\Msol$, most mismatches range from $10^{-3}$ to a few $10^{-2}$. According to the mismatch criterion~\eqref{eq:mismatch_criterion}, this would be indicative of an insufficient accuracy, pointing to probable strongly significant biases. We will compute the mismatch criterion system-by-system and show the result in Fig.~\ref{fig:set_bias_vs_mismatch} below.

We also tried to compute mismatches by comparing \phenomhm{} as a template to \seobfive{} as an injection, to control for potential issues with the \nrhybsur{} injections. We found a distribution of mismatches that is quite close to the one of either of these models when compared to \nrhybsur{}. From the point of view of mismatches, this seems to indicate that there is no short side to the ``triangle'' formed by these three models.

\subsection{Biases}\label{subsec:exploration_biases}

\begin{figure*}[t]
         \centering
         \includegraphics[width=0.99\textwidth]{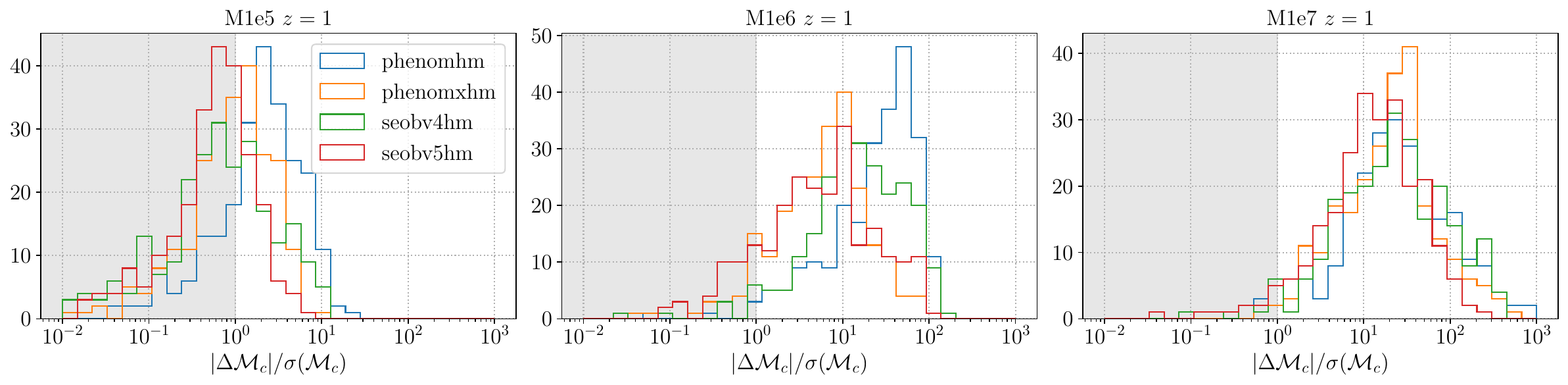}
         \includegraphics[width=0.99\textwidth]{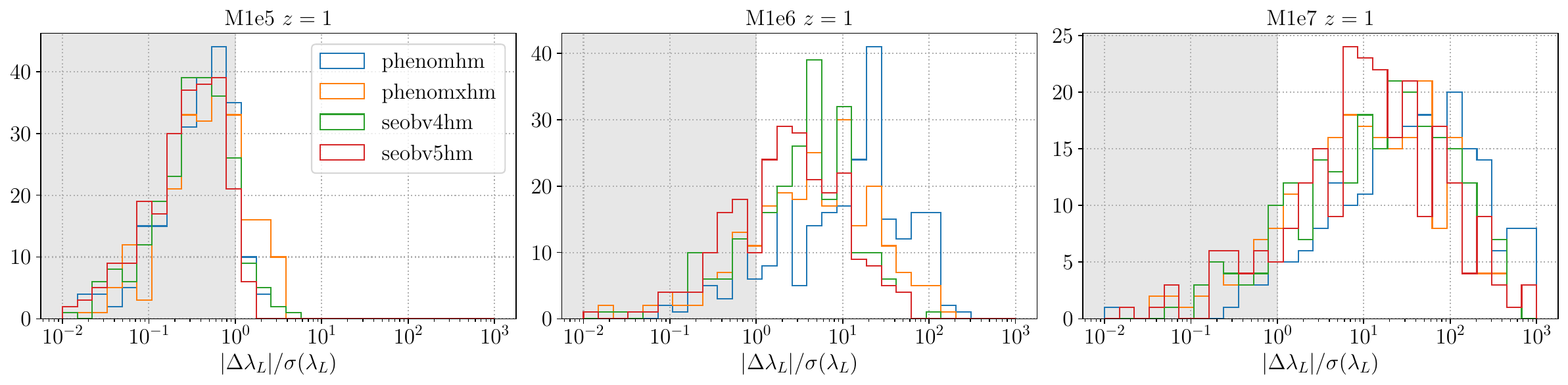}
   \caption{Histogram of the biases between best-fit parameters and true injected values, divided by the $1\sigma$ width of the marginal posterior, for our set of 240 MBHBs. Biases are measured from the closest sky mode transformation of the injection. The four colors show the results for the templates \phenomxhm{}, \seobfive{}, \seobfour{} and \phenomhm{}, with \nrhybsur{} injections. The three panels correspond to $M=[10^{5},10^{6},10^{7}]\Msol$. The parameter chosen here are on the first row the chirp mass $\Mchirp$, representing intrinsic parameters, and on the second row $\lambda_{L}$, the longitude in the LISA-frame, representing extrinsic parameters.}
   \label{fig:set_bias_over_sigma_histogram}
\end{figure*}

\begin{table*}
\begin{tabular}{ll | cccccccc  cc ccc}
\toprule
\multicolumn{2}{c}{\shortstack{\bf FD analysis at $z=1$ \\ \bf \nrhybsur{} inject.} } & \multicolumn{8}{c}{$|\Delta \theta| / \sigma(\theta)$} & \multicolumn{2}{c}{Residual SNR} & \multicolumn{3}{c}{Sky mode} \\
\cmidrule(lr){3-10} \cmidrule(lr){11-12} \cmidrule(lr){13-15}
Mass $M$ & Model & $\Mchirp$ & $q$ & $\chi_{+}$ & $\chi_{-}$ & $d_{L}$ & $\iota$ & $\lambda_{L}$ & $\beta_{L}$ & $\SNR_{\rm resid}$ & $z_{\SNR=10}$ & main & refl. & other \\
\midrule
$10^5 \Msol$ & $ \phenomxhm{} $ & $1.0_{0.1}^{4.0}$  & $1.0_{0.1}^{4.8}$  & $1.1_{0.1}^{5.3}$  & $0.8_{0.1}^{4.9}$  & $0.5_{0.1}^{2.1}$  & $0.4_{0.0}^{1.1}$  & $0.5_{0.1}^{2.5}$  & $0.4_{0.0}^{2.2}$  & $3.8_{2.0}^{7.5}$  & $0.5_{0.3}^{0.8}$  & $100 \%$  & $0 \%$  & $0 \%$ \\
               & $ \seobfive{} $ & $0.6_{0.0}^{2.5}$  & $0.9_{0.1}^{3.7}$  & $1.3_{0.2}^{6.0}$  & $0.6_{0.0}^{4.2}$  & $0.3_{0.0}^{1.7}$  & $0.4_{0.0}^{1.9}$  & $0.3_{0.0}^{0.9}$  & $0.3_{0.0}^{1.0}$  & $2.5_{1.6}^{5.2}$  & $0.3_{0.2}^{0.6}$  & $100 \%$  & $0 \%$  & $0 \%$ \\
               & $ \seobfour{} $ & $0.7_{0.0}^{6.3}$  & $0.7_{0.1}^{6.3}$  & $2.3_{0.2}^{12.4}$  & $1.3_{0.1}^{18.5}$  & $0.4_{0.0}^{2.1}$  & $0.4_{0.0}^{3.0}$  & $0.3_{0.0}^{1.4}$  & $0.3_{0.0}^{1.1}$  & $2.8_{1.5}^{9.1}$  & $0.4_{0.2}^{0.9}$  & $100 \%$  & $0 \%$  & $0 \%$ \\
               & $ \phenomhm{} $ & $2.1_{0.1}^{8.8}$  & $2.5_{0.2}^{11.7}$  & $2.1_{0.1}^{13.5}$  & $3.8_{0.4}^{38.6}$  & $0.5_{0.0}^{2.1}$  & $0.5_{0.1}^{2.0}$  & $0.4_{0.0}^{1.2}$  & $0.4_{0.0}^{1.5}$  & $4.4_{2.2}^{8.7}$  & $0.5_{0.3}^{0.9}$  & $99 \%$  & $0 \%$  & $0 \%$ \\
\midrule
$10^6 \Msol$ & $ \phenomxhm{} $ & $6.2_{0.6}^{37.1}$  & $9.6_{0.7}^{41.2}$  & $7.4_{0.8}^{44.1}$  & $14.4_{1.6}^{81.7}$  & $6.7_{0.5}^{46.8}$  & $5.4_{0.6}^{25.3}$  & $4.8_{0.2}^{60.2}$  & $5.0_{0.2}^{68.4}$  & $45.3_{19.4}^{103.1}$  & $3.4_{1.7}^{6.9}$  & $89 \%$  & $5 \%$  & $4 \%$ \\
               & $ \seobfive{} $ & $5.3_{0.4}^{55.6}$  & $9.0_{0.9}^{44.4}$  & $10.2_{0.7}^{96.2}$  & $22.3_{2.4}^{160.4}$  & $4.0_{0.4}^{18.3}$  & $4.0_{0.3}^{21.5}$  & $2.5_{0.2}^{23.5}$  & $2.4_{0.2}^{17.7}$  & $41.8_{12.0}^{114.9}$  & $3.2_{1.2}^{7.6}$  & $94 \%$  & $4 \%$  & $0 \%$ \\
               & $ \seobfour{} $ & $14.1_{1.4}^{85.6}$  & $21.5_{1.2}^{130.5}$  & $8.7_{0.5}^{64.0}$  & $25.2_{1.4}^{336.5}$  & $5.7_{0.6}^{32.7}$  & $5.6_{0.3}^{41.5}$  & $3.8_{0.1}^{25.8}$  & $3.7_{0.3}^{22.4}$  & $46.9_{14.1}^{152.0}$  & $3.6_{1.3}^{9.8}$  & $86 \%$  & $12 \%$  & $1 \%$ \\
               & $ \phenomhm{} $ & $30.2_{1.8}^{91.1}$  & $39.1_{2.3}^{165.6}$  & $37.5_{2.2}^{196.6}$  & $62.5_{3.9}^{334.4}$  & $16.4_{0.9}^{69.1}$  & $19.1_{2.1}^{76.2}$  & $13.9_{0.4}^{110.6}$  & $11.1_{0.5}^{99.2}$  & $133.5_{45.4}^{267.9}$  & $8.7_{3.5}^{16.2}$  & $64 \%$  & $20 \%$  & $15 \%$ \\
\midrule
$10^7 \Msol$ & $ \phenomxhm{} $ & $20.8_{2.0}^{146.0}$  & $26.9_{2.1}^{261.3}$  & $33.3_{1.7}^{284.2}$  & $27.9_{2.5}^{399.3}$  & $16.9_{1.8}^{187.6}$  & $16.3_{1.7}^{213.0}$  & $12.1_{0.2}^{203.6}$  & $13.8_{0.2}^{311.6}$  & $88.0_{30.2}^{388.1}$  & $6.1_{2.5}^{22.6}$  & $45 \%$  & $23 \%$  & $30 \%$ \\
               & $ \seobfive{} $ & $14.0_{1.2}^{81.2}$  & $31.6_{3.6}^{335.0}$  & $23.8_{1.3}^{287.6}$  & $46.6_{2.9}^{653.5}$  & $15.9_{0.9}^{213.8}$  & $24.8_{1.7}^{200.4}$  & $12.4_{0.2}^{224.8}$  & $11.2_{0.2}^{297.5}$  & $85.8_{26.9}^{273.1}$  & $5.9_{2.2}^{16.4}$  & $55 \%$  & $19 \%$  & $24 \%$ \\
               & $ \seobfour{} $ & $21.4_{1.1}^{235.9}$  & $35.4_{3.2}^{190.6}$  & $29.1_{2.7}^{235.5}$  & $37.1_{2.2}^{415.3}$  & $23.3_{1.8}^{213.9}$  & $44.8_{2.4}^{335.7}$  & $17.7_{0.3}^{223.6}$  & $21.8_{0.3}^{434.5}$  & $136.9_{40.9}^{508.3}$  & $8.9_{3.2}^{28.9}$  & $50 \%$  & $30 \%$  & $19 \%$ \\
               & $ \phenomhm{} $ & $25.9_{1.9}^{1140.8}$  & $45.1_{3.3}^{580.9}$  & $47.3_{3.3}^{463.3}$  & $86.0_{3.0}^{1402.7}$  & $48.7_{3.3}^{324.2}$  & $267.1_{11.7}^{1481.3}$  & $41.7_{0.7}^{1047.3}$  & $38.9_{1.0}^{1883.1}$  & $318.7_{79.3}^{1104.4}$  & $18.9_{5.5}^{61.2}$  & $34 \%$  & $17 \%$  & $48 \%$ \\
\bottomrule
\end{tabular}
\caption{Table summarizing the results of our PE runs in the FD setting for 240 MBHB signals. The rows correspond to $M=[10^{5},10^{6},10^{7}]\Msol$, and are subdivided to show the results for the four templates \phenomxhm{}, \seobfive{}, \seobfour{} and \phenomhm{}, all compared to \nrhybsur{} injections. The first columns show the parameter biases divided by the $1\sigma$ width of the marginal posterior, as in Fig~\ref{fig:set_bias_over_sigma_histogram}. Biases are measured from the closest sky mode transformation of the injection. The next columns show the residual SNR, and redshift at which that residual would be reduced to a threshold value of 10. The last columns show the frequency with which the max-likelihood point lies in each octant (see~\eqref{eq:jump_beta} and~\eqref{eq:jump_lambda}: main, reflected, or any other. Numbers with a subscript and superscript show the median and 90\% interval.}
\label{tab:set_biases_residual}
\end{table*}

\begin{figure*}[t]
         \centering
         \includegraphics[width=0.99\textwidth]{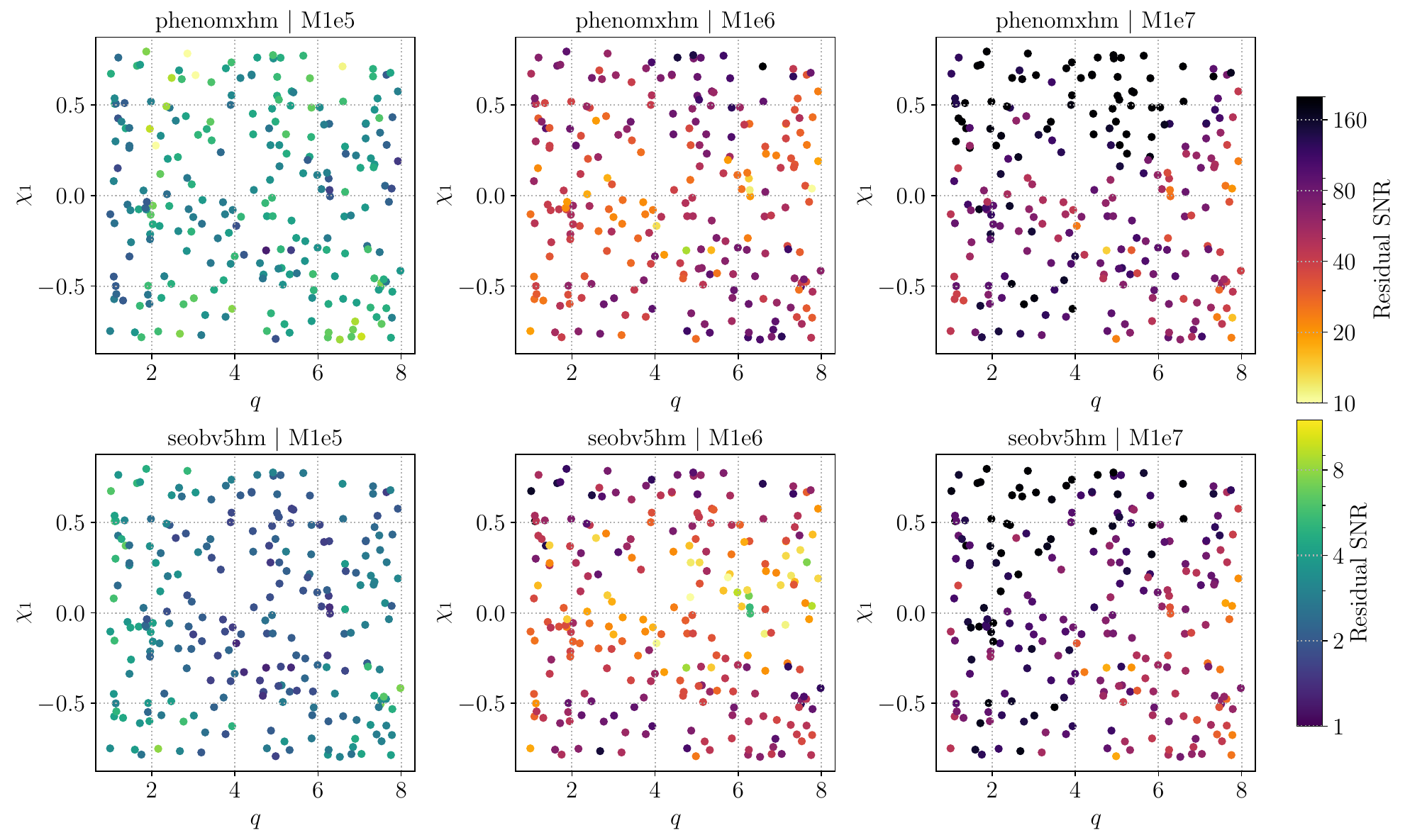}
   \caption{Residual SNR at the reference redshift $z=1$ obtained at the best-fit parameters found in our PE runs for 240 MBHBs. We only display the templates \phenomxhm{} and \seobfive{} compared to \nrhybsur{} injections. Rows show different waveform models and columns show the different masses $M=[10^{5},10^{6},10^{7}]\Msol$. The level of residual is color-coded. The axes show the mass ratio $q$ and primary aligned spin component $\chi_{1}$. Other parameters, $\chi_{2}$ and orientation parameters, are randomized in the set.}
   \label{fig:set_residual_snr_scatter}
\end{figure*}

In order to assess more systematically the significance of the parameter biases first exemplified in the previous Sec.~\ref{sec:illustration} in our large set of $N=240$ PE simulations, we will resort to simple summary diagnostics. A straightforward measure of the bias significance is given by the quantity
\be\label{eq:bias_to_uncertainty}
	|\Delta \theta^{i}| / \sigma(\theta^{i}) 
\ee
computed for each parameter $i=1,\dots,d$. This measure corresponds to a picture of a Gaussian-looking 1D posterior distribution, with this ratio giving us a sense of what would be the confidence interval at which the true parameters lie. In our case, the bias $|\Delta \theta^{i}| $ is the distance between the max-likelihood point found by the MCMC chains and the injected paraemters, and $\sigma(\theta^{i})$ will be estimated from the covariance of the samples.

Due to the possibility of the chains landing on the wrong mode in the sky, as illustrated in Fig.~\ref{fig:contour_pe_ugly}, we implement the following rules:
\begin{itemize}
	\item the biases are measured between the max-likelihood point and the closest degenerate sky position for the injected parameters (sky mode), among the eight generated by the rules~\eqref{eq:jump_lambda} and~\eqref{eq:jump_beta};
	\item the sky mode information is stored and reported separately;
	\item in order to avoid the effects of the sky multimodality on the estimation of the covariance, we restrict the chains to the octant of the sky that was selected by the max-likelihood parameters, and only then compute their covariance.
\end{itemize}

We note that~\cite{Clyne:2026ceu} propose to use the Mahalonobis distance given as $\sqrt{\bm{b}^{T} \cdot \bm{\Sigma}^{-1} \cdot \bm{b}}$, with $\bm{b}$ and $\bm{\Sigma}$ the full $d$-dimensional bias vector and covariance matrix; this presents the advantage of presenting a single number for a multidimensional distance (although it would need a similar adaptation to multimodal posteriors). We did not attempt the calculation; splitting between parameters allows a finer perception of the role of intrinsic and extrinsic parameters, which is welcome as the consequences of a bias in the masses or in the sky position are not the same. However, a 1D bias measurement sometimes give a close distance by accident in some parameters by a projection effect, while the full-dimensional distance is fair by construction.

Fig.~\ref{fig:set_bias_over_sigma_histogram} shows histograms of those bias-to-uncertainy ratios~\eqref{eq:bias_to_uncertainty}, for the three masses $M=[10^{5}, 10^{6}, 10^{7}] \Msol$ in the different panels, with the four waveform models that we test in different colors. For illustrative purposes, we choose the parameters $\Mchirp$ and $\lambda_{L}$, as representative of biases in the intrinsic parameters and in the extrinsic parameters, respectively. The grey region $|\Delta \theta^{i}| / \sigma(\theta^{i}) < 1$ indicates that no significant bias is found in PE (in that regime, the bias itself might not be very well measured by the PE, since it is not an optimizer).

We first observe that the anticipated conclusion from the level of mismatches and SNRs, as seen in Figs.~\ref{fig:set_snr} and~\ref{fig:set_mismatch}, unfortunately holds: for golden events at $z=1$, the waveform disagreement are large enough to cause very significant biases, at least at moderate-to-high mass. At $M=10^{5}\Msol$, the distribution of bias-to-uncertainty ratios extend well below one, up to a bias $\lesssim 10\sigma$ for the best models in $\Mchirp$, and up to a few $\sigma$ in $\lambda_{L}$. At $M=10^{6}\Msol$, however, we start to see biases in the range $\sim 10\sigma$, while at $M=10^{7}\Msol$, we reach biases of $10-100\sigma$. The parameters $\Mchirp$ and $\lambda_{L}$ are close in behaviour, with the difference that $\lambda_{L}$ shows more contrast: from no significant biases at low masses to larger biases that $\Mchirp$ at high masses. We recall that this comparison across masses is done at a fixed $z=1$; higher masses have higher SNR, which directly makes the biases more significant by shrinking statistical uncertainties.

Fig.~\ref{fig:set_bias_over_sigma_histogram} show results at low redshift $z=1$; in the measures $|\Delta \theta^{i}| / \sigma(\theta^{i}) $, the numerator is fixed while the denominator scales (in a first approximation) as $\sim \SNR^{-1} \sim d_{L}$. Increasing the luminosity distance would shift the entire histograms by the same factor to the left. The MBHBs that LISA will observe will come from the near-entire observable universe, up to $z\simeq 10$. At moderate to high redshift, the pessimistic diagnostic shown in Fig.~\ref{fig:set_bias_over_sigma_histogram} would be tempered.

The comparison of the four waveform models in Fig.~\ref{fig:set_bias_over_sigma_histogram} follows more or less their comparison for mismatches in Fig.~\ref{fig:set_mismatch}. \phenomxhm{} and \seobfive are largely comparable in all cases. \seobfour{} is noticeably worse than the more recent models at $M=10^{7}\Msol$, while the hierarchy is less clear in the worst case, at $M=10^{7}\Msol$. \phenomhm{} leads to significantly larger biases than the others.

We found that the trends are more or less the same for other intrinsic parameters and extrinsic parameters. We summarize in Table~\ref{tab:set_biases_residual} the median values and 90\% quantiles of the bias-to-uncertainty quantitites~\eqref{eq:bias_to_uncertainty} for all parameters (leaving out the time, phase and polarization as they could be affected by convention choices). Extrinsic parameters seem easier at $M=10^{5}\Msol$. The spins, and notably the combination $\chi_{-}$, are a bit more challenging than other parameters. The hierarchy between models that we already described is visible in the table.

We also show additional quantites in Table~\ref{tab:set_biases_residual}. First, the SNR of residuals at best-fit parameters is an important measure, since it decides whether the improper signal subtraction with imperfect waveforms could affect the LISA global fit. It is computed as
\be\label{eq:residual_snr}
	\rho^{2}_{\rm resid} = \sum_{K=A,E} ( d_{K} - s_{K}(\bm{\theta}_{\rm bf}) | d_{K} - s_{K}(\bm{\theta}_{\rm bf}) ) \,.
\ee
We see that the values are small at $M=10^{5}\Msol$, with a few units of SNR. At $M=10^{6}\Msol$, however, the residual SNRs reach $\sim 40$ for the recent models, and $\sim 80$ at $M=10^{7}\Msol$. Although this can be contrasted with the total SNRs of more than a thousand for LISA MBHBs at these masses (see Fig.~\ref{fig:set_snr}), this level of residuals would be ``detectable'' as stand-alone extra signal. The effect of such residuals on the parameter estimation of other LISA sources could be non-negligible. Table~\ref{tab:set_biases_residual} also shows the redshift at which the source should be placed for this residual SNR to pass below the threshold $\SNR_{\rm resid}=10$, computing the non-linear relation between luminosity distance (and SNR) and redshif using the \texttt{Planck15} cosmology of \texttt{astropy}; for \seobfive{} and \phenomxhm{}, the median values are at $3-4$ for $M=10^{6}\Msol$, but pass at $\sim 6$ for $M=10^{7}\Msol$.

Finally, Table~\ref{tab:set_biases_residual} reports the frequency with which the approximate templates recover each of the possible sky modes. The max-likelihood parameters are listed as either belonging to the same sky mode as the injection, to the reflected sky mode~\eqref{eq:jump_beta}, or to one of the 6 other sky octants. Note that we are not distinguishing here between different situations: the final posterior can be unimodal on the wrong sky mode, excluding the true sky mode; or it can be multimodal with some support on both.

In an attempt to map the waveform differences in parameter space, we show in Fig.~\ref{fig:set_residual_snr_scatter} the values of the residual SNR~\eqref{eq:residual_snr}, shown color-coded across the parameter space in $(q, \chi_{1})$, for the three mass values, and for the two modern models \phenomxhm{} and \seobfive{}. The other spin $\chi_{2}$ is not shown, and takes random values in $[-0.8,0.8]$. We do not observe strong patterns in parameter space; the high aligned spin region appears as more challenging for all masses, while the non-spinning regaion is most favorable. The high-$q$ region does not appear as problematic. We observe that there is correlation between the two waveform models, with the no-spinning region favorable for both for instance.

Alongside the parameter estimation runs reported in those figures, we also performed a set of injections with \seobfive{}, recovered with \phenomxhm{} as a template. This important check allow  issues with the \nrhybsur{} injections. The resulting distribution of biases and their significance is roughly comparable to the ones obtained with \seobfive{} or \phenomxhm{} templates against \nrhybsur{}; this is somewhat expected from the likeness ot the mismatch distribution in these different settings. Thus, for biases and mismatches alike, the two modern FD models we investigate are at a distance that is comparable to their distance from \nrhybsur{}.

\subsection{Comparison to the mismatch criterion}\label{subsec:exploration_mismatch_criterion}

\begin{figure*}[t]
         \centering
         \includegraphics[width=0.99\textwidth]{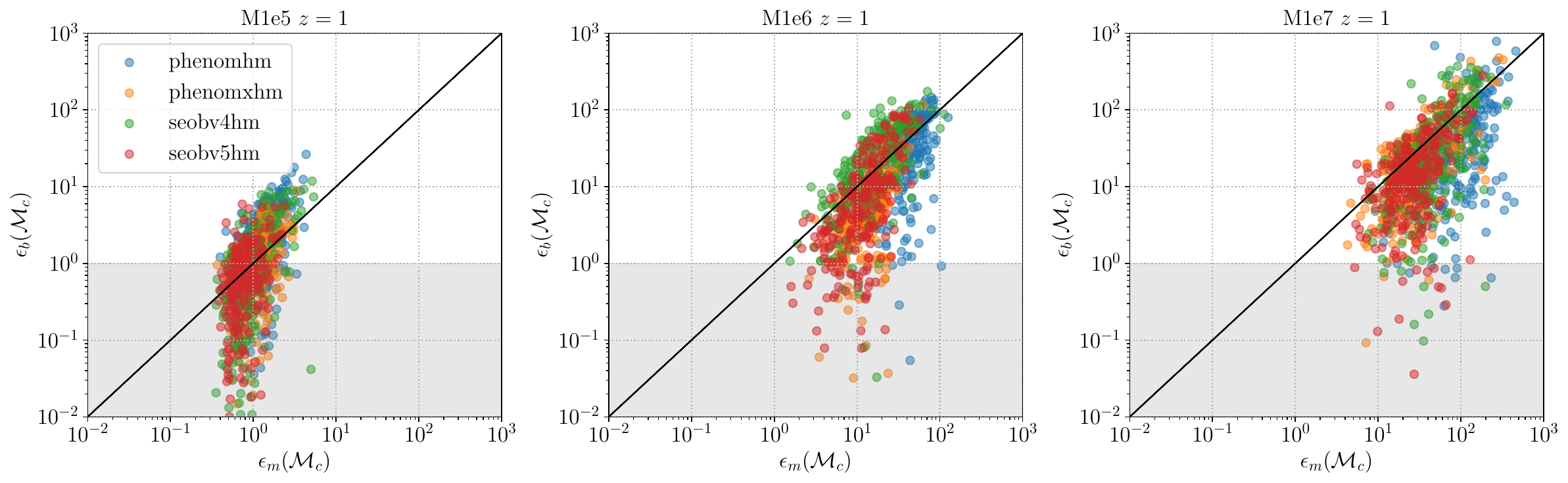}
         \includegraphics[width=0.99\textwidth]{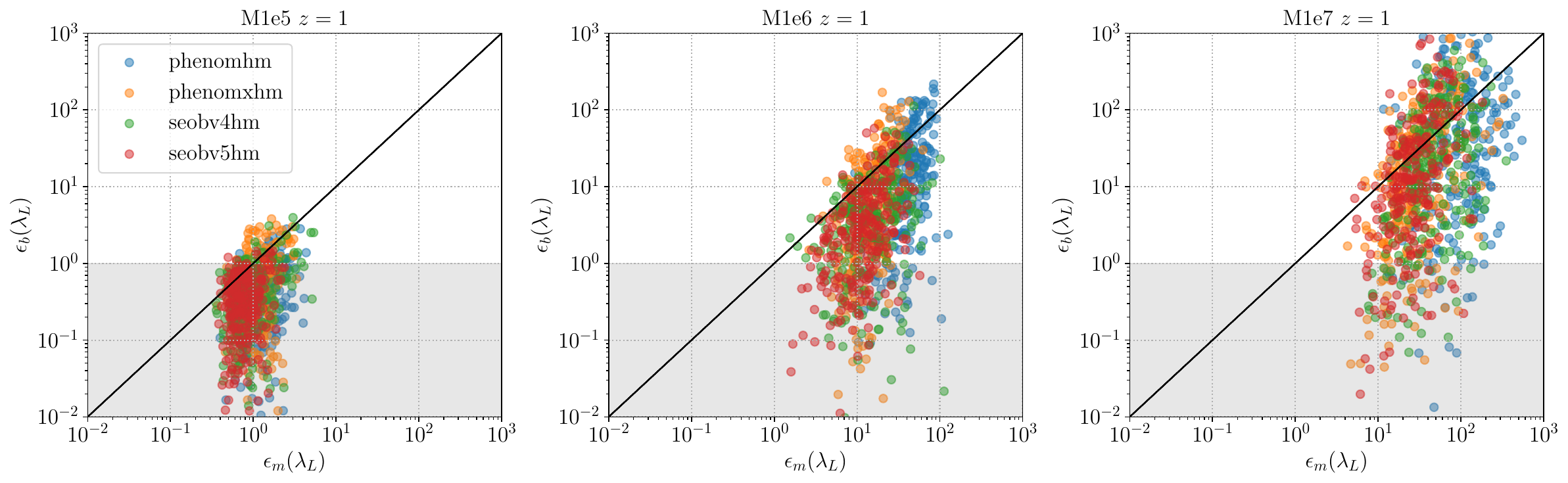}
   \caption{Comparison of the two quantities $\epsilon_{m}$, $\epsilon_{b}$ defined in~\eqref{eq:def_epsilon_mb}. $\epsilon_{m}$ is built from the mismatch criterion, while $\epsilon_{b}$ shows the bias-to-uncertainty ratio found in PE runs. Below the diagonal, the mismatch criterion is found to be too pessimistic with respect to the result of the full PE. Different wavefrom models are shown in different colors, and the three columns show different masses. The top row shows the result for the chirp mass $\Mchirp$, and the bottom row for the LISA-frame longitude $\lambda_{L}$.}
   \label{fig:set_bias_vs_mismatch}
\end{figure*}

As explained in Sec.~\ref{subsec:mismatch} above, the mismatch criterion~\eqref{eq:mismatch_criterion} is the simplest, first proxy for waveform accuracy that can be considered in waveform modelling. We want to assess how well this simplified predictor would fare compared to full PE results. 

To this end, we define two quantities, $\epsilon_{b}$ and $\epsilon_{m}$, rescaled so that they will take the value 1 at the edge of significance of the bias in both approaches:
\begin{subequations}\label{eq:def_epsilon_mb}
\begin{align}
	\epsilon_{b} &= \frac{ |\Delta \theta^{i}| }{ \sigma(\theta^{i})} \,, \nn\\
	\epsilon_{m} &= \sqrt{\frac{2 \SNR^{2} }{d} \mathrm{MM}_{+\times}} \,.
\end{align}
\end{subequations}
$\epsilon_{b}$ is computed for a given parameter and is simply a new notation for the bias-to-uncertainy ratio~\eqref{eq:bias_to_uncertainty}; for a value 1, the bias is comparable to the $1\sigma$ width of the posterior. $\epsilon_{m}$ is a rephrasing of the mismatch criterion~\eqref{eq:mismatch_criterion}: for a value 1, we would be saturating the inequality indicating significant biases. We defined both quantities so that, all other things fixed, they scale as $\sim \SNR$; the scaling is exact for $\epsilon_{m}$, but not for $\epsilon_{b}$ since real posteriors are not Gaussian and only follow $\sigma \sim 1/\SNR$ in the high-SNR limit.

Fig.~\ref{fig:set_bias_vs_mismatch} shows the relation between $\epsilon_{m}$ and $\epsilon_{m}$, for all masses and all waveform models, keeping as before only the parameters $\Mchirp$ and $\lambda_{L}$ as representative of the intrinsic and extrinsic parameters. Changing the distance of the source, and therefore the SNR, would rescale both $\epsilon$ identically (at least, approximately for $\epsilon_{b}$), so it would shift the entire cloud of points along the diagonal. If the mismatch criterion was an accurate diagnostic, we would have that the bias becomes significant, $\epsilon_{b}\sim 1$, when the mismatch criterion is saturated, $\epsilon_{m} \sim 1$. As a result, points below the diagonal indicate that the mismatch criterion is too pessimistic: $\epsilon_{b} < \epsilon_{m}$ means that at an $\SNR$ such that $\epsilon_{m} = 1$, we would have $\epsilon_{b} < 1$: a non-significant bias at the SNR predicted by the mismatch criterion as problematic. The region $\epsilon_{b}< 1$ is grayed, to indicate that when significant bias has been detected in PE, the bias itself is not well measured since we use a sampler and not an optimizer. 

We observe an overall trend of a higher $\epsilon_{m}$ corresponding to a higher $\epsilon_{b}$, but with a lot of fuzziness in the relation. A large tail of values $\epsilon_{b} < \epsilon_{m}$ indicate that the mismatch criterion is overly pessimistic in these cases. At the same time, a sizeable proportion of systems lies at or near the line $\epsilon_{b} = \epsilon_{m}$, with some systems slightly above it. This shows that the mismatch criterion can also be saturated, and that we cannot simply declare it as always too conservative. The relation is less clear at $M=10^{7}\Msol$ for $\lambda_{L}$.

It would be interesting, as proposed in~\cite{Toubiana:2024car}, to correct the mismatch criterion by the effect of the imperfect waveform reconstruction at the best-fit parameters. We leave this for future work.

\section{Time-domain examples with NR injections}\label{sec:nr_injections}

\subsection{Analysis settings}\label{subsec:nr_injections_settings}

\begin{figure}[t]
         \centering
         \includegraphics[width=0.39\textwidth]{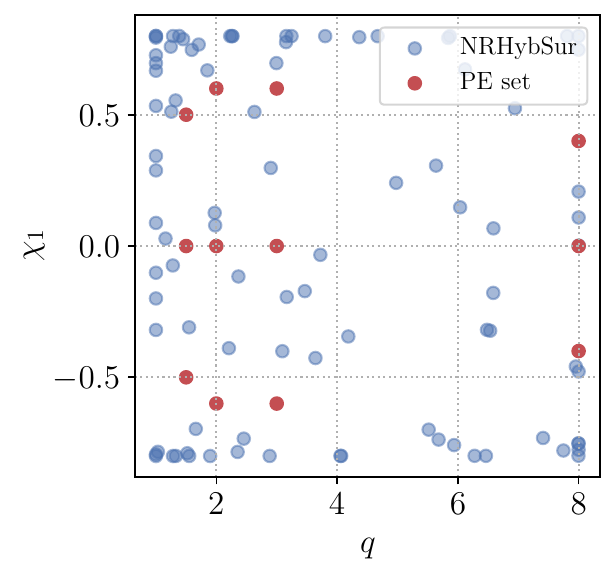}
   \caption{Parameter-space location of our 12 selected NR waveforms for our TD analysis, in red, overlayed with the set of NR SXS simulations used to trained the \nrhybsur{} model, in blue. The two sets have been check to have no exact overlap. We show only the msas ratio $q$ and the primary aligned spin component $\chi_{1}$, while $\chi_{2}$ is also varying.}
   \label{fig:nr_set_selection}
\end{figure}

\begin{table}
\begin{tabular}{l | ccc cc}
\toprule
\multicolumn{1}{c}{\shortstack{\bf NR injections} } & \multicolumn{3}{c}{} & \multicolumn{2}{c}{SNR} \\
\cmidrule(lr){2-4} \cmidrule(lr){5-6}
 \sxs{} Id & $q$ & $\chi_{1}$ & $\chi_{2}$ & $M=10^{6}\Msol$ & $M=10^{7}\Msol$ \\
 \midrule
 \texttt{SXS:BBH:3984}  & 1.5 & 0.0 & 0.0 & 2458.1 & 6263.7 \\
\texttt{SXS:BBH:2336}  & 1.5 & 0.5 & -0.0 & 2671.6 & 8037.4 \\
\texttt{SXS:BBH:2337}  & 1.5 & -0.5 & 0.0 & 2256.6 & 5150.8 \\
\texttt{SXS:BBH:2497}  & 2.0 & 0.0 & 0.0 & 2339.9 & 6155.7 \\
\texttt{SXS:BBH:2128}  & 2.0 & 0.6 & -0.6 & 2504.5 & 7986.4 \\
\texttt{SXS:BBH:2111}  & 2.0 & -0.6 & 0.6 & 2162.2 & 4881.4 \\
\texttt{SXS:BBH:2265}  & 3.0 & 0.0 & 0.0 & 2046.9 & 4850.7 \\
\texttt{SXS:BBH:2138}  & 3.0 & -0.6 & 0.4 & 1884.3 & 4145.3 \\
\texttt{SXS:BBH:2160}  & 3.0 & 0.6 & -0.4 & 2331.7 & 7640.4 \\
\texttt{SXS:BBH:2493}  & 8.0 & 0.0 & -0.0 & 1287.3 & 2251.3 \\
\texttt{SXS:BBH:2680}  & 8.0 & 0.4 & -0.0 & 1505.8 & 3523.7 \\
\texttt{SXS:BBH:2785}  & 8.0 & -0.4 & 0.0 & 1155.7 & 2281.4 \\
\bottomrule
\end{tabular}
\caption{SXS Ids, parameters and SNRs of our 12 selected NR waveforms for our TD analysis. The last columns show the SNR for the two masses $M=[10^{6},10^{7}]\Msol$.}
\label{tab:nr_injections}
\end{table}

In order to explore further waveform accuracy, we perform NR injections, recovering with NR-surrogate templates. Here, the settings of the analysis change, as explained in Sec.~\ref{subsubsec:td_response}: we work with a direct time-domain implementation of second-generation TDI, while still keeping the simplifying assumption of equal and rigid armlengths for the constellation. The injections will be short signals produced from NR \sxs{} waveforms, while the templates will be the \nrhybsur{} waveforms. We will only explore the masses $M=[10^{6}, 10^{7}]\Msol$, and we will consider signals shortened to cover the merger and only part of the late inspiral: NR waveforms are given in geometric units with a given length in $t/M$, and require a certain sampling interval . We pick segment lengths of:
\begin{itemize}
	\item at $M=10^{6}\Msol$: $T=8.5hr$, $dt=2.5s$, $T/M=6215.1$, $dt/M=0.5$, $Mf_{\rm Nyquist}=1.0$, $N=12245$
	\item at $M=10^{7}\Msol$: $T=22.8hr$, $dt=5.0s$, $T/M=1663.1$, $dt/M=0.1$, $Mf_{\rm Nyquist}=4.9$, $N=16382$
\end{itemize}
Overall, these settings allow us to work with relatively compact data vectors of just a few thousands time samples, which permits reasonably fast likelihoods  using the method described in Sec~\ref{subsubsec:td_response} that directly interpolates the waveform $h_{+},h_{\times}$ across delayed TDI times.

The fact that we restrict ourselves to short signals could have consequences. On one hand, most of the SNR and most of the information on the physical parameters should be concentrated at merger; in addition, most of the difficulty in modelling the signals is expected to come from the merger and ringdown, as hinted to by the fact that we found high masses to be the most challenging in the FD study. On the other hand, we make the waveform modelling easier since the inspiral is cut and does not need to be kept phase-coherent; the sky posteriors will also be more degenerate, since some of the degeneracy-breaking information comes from the low-SNR long inspiral. Ultimately, we are limited by the length of NR waveforms, and performing a hybridization with another waveform model to get a long inspiral would come with its own errors, complicating the interpretation.

We select a set of 12 NR waveforms available in the \sxs{} catalog, that we pick by hand within the training range of \nrhybsur{}. We made sure to pick waveforms that were not part of the training set: the chosen waveforms were produced after the publication of \nrhybsur{}, but might have earlier versions; the training set in~\cite{Varma:2018mmi} is described as comprising the \sxs{} Ids \texttt{SXS:BBH:1419} to \texttt{SXS:BBH:1509}, with an extra symmetrization by exchange of the spins at $q=1$, and we checked explicitly for a possible overlap. The waveforms we ended up choosing have ``round'' numbers as parameters, and are listed in Table~\ref{tab:nr_injections} with their intrinsic parameters $[q,\chi_{1},\chi_{2}]$. Fig.~\ref{fig:nr_set_selection} shows the localization of the training waveforms of \nrhybsur{} and our 12 test waveforms in parameter space.

The other physical parameters are not randomized; we take $z=1$, and the orientation parameters are $[\iota, \phi, \lambda_{L}, \beta_{L}, \psi_{L}] = [\pi/3, 0.7, 1.0, \pi/6, 1.2]$; the $\iota$ and $\beta$ are their median (absolute) values under randomization, with arbitrary values for the rest.

The tempering plan is similar as the one we used in Sec.~\ref{sec:exploration}: the highest temperature is chosen so that the analysis starts at $\rho_{T} = 50$, with 6 blocks decreasing logarithmically this temperature down to $T=1$ for the last one. The number of iterations in the blocks is $N_{\rm iter} = [5000, 1000, 1000, 1000, 1000, 5000]$, with a longer block at $T=1$ in order to better resolve the posterior at $z=1$. 

\subsection{Parameter estimation results}\label{subsec:nr_injections_pe}

\begin{figure*}[t]
         \centering
         \includegraphics[width=0.99\textwidth]{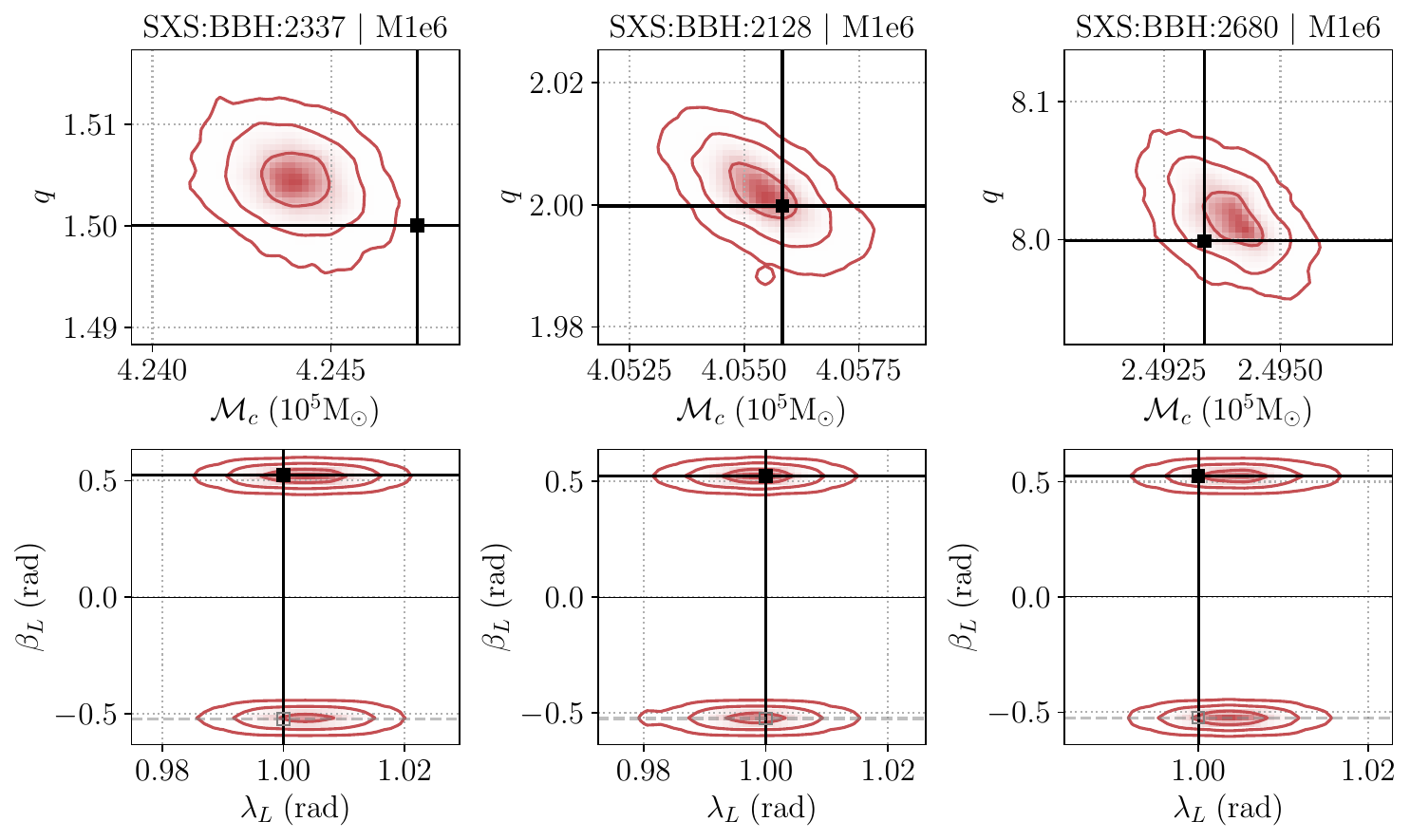}
   \caption{Contour plots for the posteriors produced by our PE runs in the TD analysis, with NR SXS injections and \nrhybsur{} templates on a short merger-only segment. For illustration, we picked three examples from our set of 12. The top row shows the posterior in $(\Mchirp, q)$, and the bottom row shows the LISA-frame sky position $(\lambda_{L}, \beta_{L})$. The black cross represents the true injected parameters, and the grey square is the reflected sky position. The total mass is $M=10^{6}\Msol$.}
   \label{fig:nr_nrhybsur_contours_M1e6}
\end{figure*}

\begin{figure*}[t]
         \centering
         \includegraphics[width=0.99\textwidth]{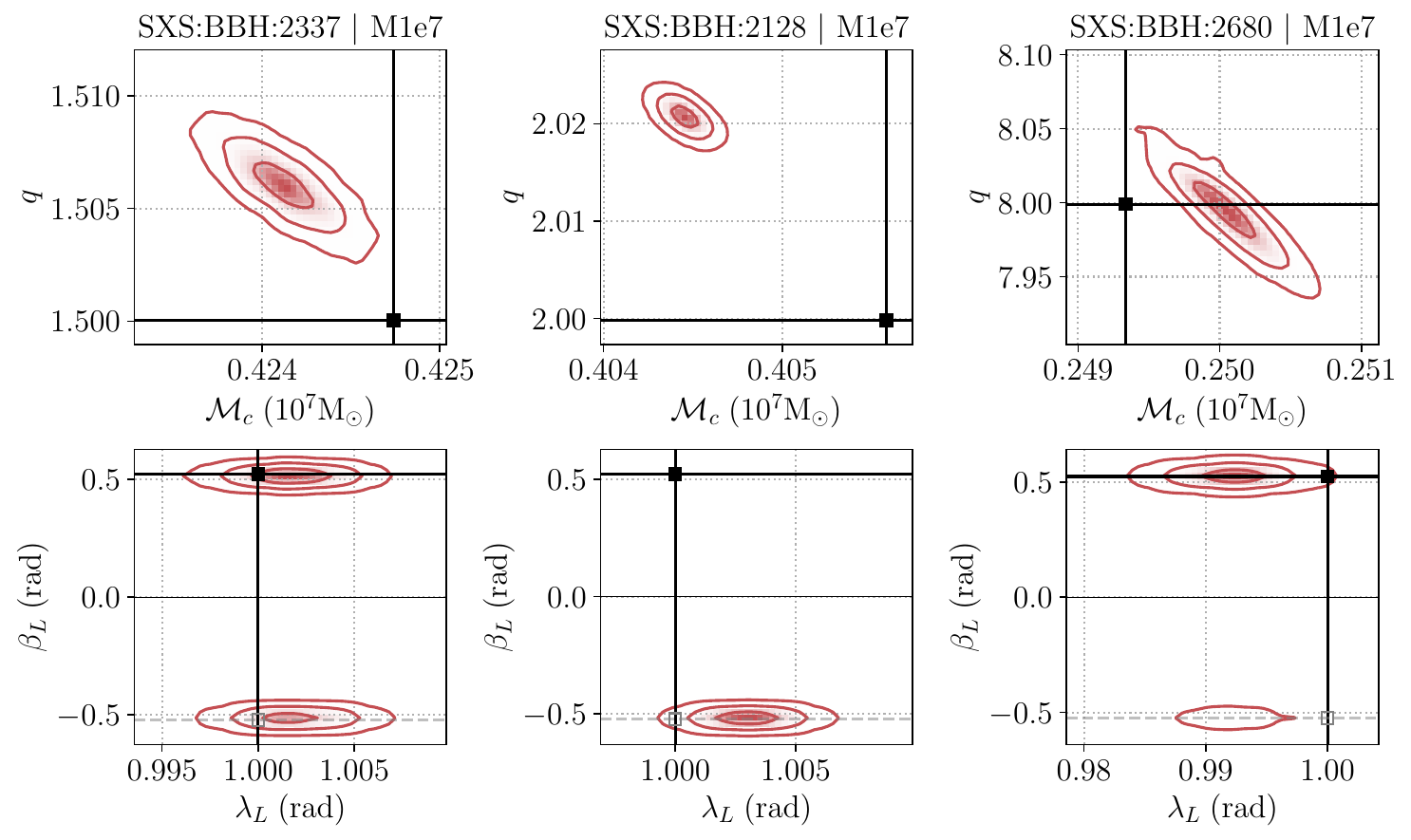}
   \caption{Same as Fig~\ref{fig:nr_nrhybsur_contours_M1e6}, but with $M=10^{7}\Msol$.}
   \label{fig:nr_nrhybsur_contours_M1e7}
\end{figure*}

\begin{figure*}[t]
         \centering
         \includegraphics[width=0.99\textwidth]{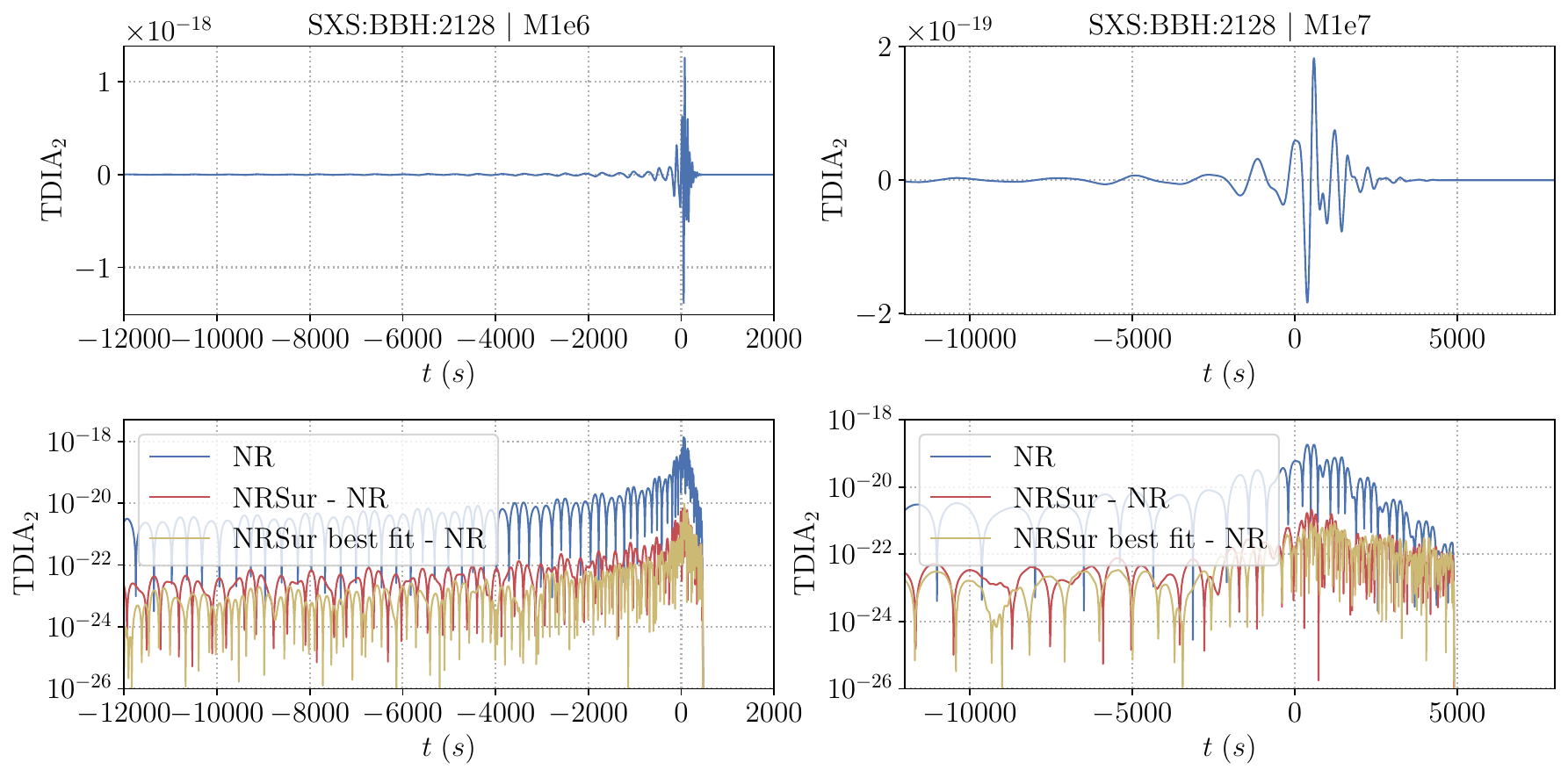}
   \caption{TDI signals and residuals for one of our simulations comparing \nrhybsur{} templates to NR SXS injections. We show the second-generation TDI signal $A_{2}$, which is not whitened ($E_{2}$ is similar and is not shown). The two columns show the masses $M=[10^{6},10^{7}]\Msol$. The bottom panels show the base injected signal in blue, the residual obtained with only a phase alignment in red, and the residual obtained at the best-fit parameters of PE $\bm{\theta}_{\rm bf}$ in yellow.}
   \label{fig:tdsignal_nr_nrhybsur_example}
\end{figure*}

\begin{table*}
\begin{tabular}{ll | cccccccc  cc ccc}
\toprule
\multicolumn{2}{c}{\shortstack{\bf TD analysis at $z=1$ \\ \bf \sxs{} inject. \\ \bf \nrhybsur{} templ.} } & \multicolumn{8}{c}{$|\Delta \theta| / \sigma(\theta)$} & \multicolumn{2}{c}{Residual SNR} & \multicolumn{3}{c}{Sky mode} \\
\cmidrule(lr){3-10} \cmidrule(lr){11-12} \cmidrule(lr){13-15}
Mass $M$ & \sxs{} Id & $\Mchirp$ & $q$ & $\chi_{+}$ & $\chi_{-}$ & $d_{L}$ & $\iota$ & $\lambda_{L}$ & $\beta_{L}$ & $\SNR_{\rm resid}$ & $z_{\SNR=10}$ & main & refl. & other \\
\midrule
$10^6 \Msol$ & $ \texttt{SXS:BBH:3984} $ & $0.8$  & $0.1$  & $2.3$  & $0.1$  & $0.6$  & $0.3$  & $0.3$  & $0.5$  & $4.0$  & $0.5$  & $ \checkmark $ & $ \times $ & $ \times $ \\
                & $ \texttt{SXS:BBH:2336} $ & $0.1$  & $1.4$  & $0.3$  & $1.0$  & $1.2$  & $1.3$  & $1.3$  & $0.0$  & $6.9$  & $0.7$  & $ \checkmark $ & $ \times $ & $ \times $ \\
                & $ \texttt{SXS:BBH:2337} $ & $1.3$  & $1.9$  & $2.1$  & $0.6$  & $0.5$  & $0.6$  & $0.8$  & $2.4$  & $3.4$  & $0.4$  & $ \checkmark $ & $ \times $ & $ \times $ \\
                & $ \texttt{SXS:BBH:2497} $ & $0.7$  & $1.6$  & $0.3$  & $2.3$  & $0.9$  & $0.0$  & $0.1$  & $1.8$  & $4.6$  & $0.5$  & $ \checkmark $ & $ \times $ & $ \times $ \\
                & $ \texttt{SXS:BBH:2128} $ & $0.0$  & $0.5$  & $0.6$  & $0.9$  & $0.8$  & $0.5$  & $0.4$  & $0.7$  & $5.8$  & $0.6$  & $ \checkmark $ & $ \times $ & $ \times $ \\
                & $ \texttt{SXS:BBH:2111} $ & $0.9$  & $2.1$  & $0.3$  & $2.2$  & $2.7$  & $0.5$  & $0.1$  & $4.3$  & $9.8$  & $1.0$  & $ \checkmark $ & $ \times $ & $ \times $ \\
                & $ \texttt{SXS:BBH:2265} $ & $0.3$  & $0.8$  & $2.4$  & $3.2$  & $1.7$  & $0.5$  & $0.1$  & $2.5$  & $10.4$  & $1.0$  & $ \times $ & $ \checkmark $ & $ \times $ \\
                & $ \texttt{SXS:BBH:2138} $ & $0.6$  & $2.4$  & $0.5$  & $2.9$  & $2.1$  & $2.0$  & $1.7$  & $0.9$  & $12.3$  & $1.2$  & $ \checkmark $ & $ \times $ & $ \times $ \\
                & $ \texttt{SXS:BBH:2160} $ & $0.3$  & $0.6$  & $0.4$  & $0.7$  & $1.0$  & $0.6$  & $0.6$  & $0.5$  & $3.8$  & $0.5$  & $ \times $ & $ \checkmark $ & $ \times $ \\
                & $ \texttt{SXS:BBH:2493} $ & $0.0$  & $0.8$  & $0.2$  & $0.3$  & $0.3$  & $0.2$  & $0.0$  & $0.1$  & $3.6$  & $0.4$  & $ \checkmark $ & $ \times $ & $ \times $ \\
                & $ \texttt{SXS:BBH:2680} $ & $0.0$  & $1.4$  & $0.5$  & $1.1$  & $0.4$  & $1.1$  & $1.1$  & $0.2$  & $4.8$  & $0.6$  & $ \times $ & $ \checkmark $ & $ \times $ \\
                & $ \texttt{SXS:BBH:2785} $ & $0.1$  & $0.0$  & $0.1$  & $0.6$  & $0.2$  & $0.2$  & $0.2$  & $0.0$  & $2.7$  & $0.3$  & $ \checkmark $ & $ \times $ & $ \times $ \\
\midrule
$10^7 \Msol$ & $ \texttt{SXS:BBH:3984} $ & $4.7$  & $18.9$  & $0.9$  & $6.3$  & $2.2$  & $9.7$  & $8.1$  & $1.5$  & $26.9$  & $2.2$  & $ \checkmark $ & $ \times $ & $ \times $ \\
                & $ \texttt{SXS:BBH:2336} $ & $2.9$  & $13.4$  & $2.5$  & $3.5$  & $1.4$  & $0.2$  & $0.1$  & $0.9$  & $28.3$  & $2.3$  & $ \times $ & $ \checkmark $ & $ \times $ \\
                & $ \texttt{SXS:BBH:2337} $ & $2.0$  & $5.9$  & $1.1$  & $9.1$  & $2.6$  & $1.8$  & $1.1$  & $4.4$  & $17.6$  & $1.6$  & $ \checkmark $ & $ \times $ & $ \times $ \\
                & $ \texttt{SXS:BBH:2497} $ & $0.5$  & $0.5$  & $0.5$  & $0.2$  & $6.0$  & $5.6$  & $4.9$  & $1.4$  & $27.4$  & $2.3$  & $ \checkmark $ & $ \times $ & $ \times $ \\
                & $ \texttt{SXS:BBH:2128} $ & $9.8$  & $21.7$  & $1.9$  & $6.3$  & $2.7$  & $2.6$  & $2.4$  & $0.4$  & $28.4$  & $2.3$  & $ \times $ & $ \checkmark $ & $ \times $ \\
                & $ \texttt{SXS:BBH:2111} $ & $0.2$  & $6.8$  & $0.2$  & $4.2$  & $1.1$  & $1.6$  & $1.8$  & $1.9$  & $36.5$  & $2.9$  & $ \checkmark $ & $ \times $ & $ \times $ \\
                & $ \texttt{SXS:BBH:2265} $ & $2.8$  & $1.1$  & $3.7$  & $6.3$  & $7.3$  & $7.2$  & $6.9$  & $0.5$  & $43.1$  & $3.3$  & $ \checkmark $ & $ \times $ & $ \times $ \\
                & $ \texttt{SXS:BBH:2138} $ & $2.6$  & $3.5$  & $4.1$  & $0.1$  & $3.5$  & $2.5$  & $2.0$  & $1.3$  & $36.1$  & $2.9$  & $ \checkmark $ & $ \times $ & $ \times $ \\
                & $ \texttt{SXS:BBH:2160} $ & $4.4$  & $1.5$  & $2.1$  & $6.5$  & $5.7$  & $3.1$  & $3.1$  & $0.2$  & $21.4$  & $1.9$  & $ \checkmark $ & $ \times $ & $ \times $ \\
                & $ \texttt{SXS:BBH:2493} $ & $0.2$  & $1.1$  & $1.4$  & $3.2$  & $2.6$  & $1.6$  & $1.1$  & $2.9$  & $16.7$  & $1.5$  & $ \checkmark $ & $ \times $ & $ \times $ \\
                & $ \texttt{SXS:BBH:2680} $ & $1.9$  & $0.5$  & $1.0$  & $2.1$  & $0.1$  & $3.5$  & $3.2$  & $2.0$  & $18.0$  & $1.6$  & $ \checkmark $ & $ \times $ & $ \times $ \\
                & $ \texttt{SXS:BBH:2785} $ & $1.5$  & $0.9$  & $2.5$  & $1.1$  & $0.4$  & $0.8$  & $0.8$  & $1.0$  & $16.6$  & $1.5$  & $ \checkmark $ & $ \times $ & $ \times $ \\
\bottomrule
\end{tabular}
\caption{Table summarizing the results of our PE runs in the TD setting for 12 MBHB signals. The rows correspond to $M=[10^{6},10^{7}]\Msol$, and are subdivided to show the results for indiviual systems. All the results are for \nrhybsur{} templates compared to NR SXS injections. The first columns show the parameter biases divided by the $1\sigma$ width of the marginal posterior, as in Fig~\ref{fig:set_bias_over_sigma_histogram}. Biases are measured from the closest sky mode transformation of the injection. The next columns show the residual SNR, and redshift at which that residual would be reduced to a threshold value of 10. The last columns show the octant in which the max-likelihood point lies (see~\eqref{eq:jump_beta} and~\eqref{eq:jump_lambda}: main, reflected, or any other. This includes bimodal situations where the truth still lies within the contour.}
\label{tab:nr_nrsur_bias_residual}
\end{table*}

The results of our example PE runs are reported in Table~\ref{tab:nr_nrsur_bias_residual}, following the same conventions and definitions as were used for Table~\ref{tab:set_biases_residual} in the FD study.

We also show a subset of contour plots obtained, at the reference redshift $z=1$. Instead of showing full corner plots, we only show contours for the parameter pairs $(\Mchirp,q)$ and $(\lambda_{L}, \beta_{L})$, with the black cross indicating the injected parameters and the grey square indicated the reflected sky position. We pick arbitrarily the simulations $\texttt{SXS:BBH:2337}$, $\texttt{SXS:BBH:2128}$ and $\texttt{SXS:BBH:2680}$, in order to illustrate the different situations encountered by the posteriors.

We see that the results are quite good for $M=10^{6}\Msol$: for intrinsic parameters, the truth lies within a few $\sigma$ of the posterior peak, slightly outside of the 2D $3\sigma$ contour for $\texttt{SXS:BBH:2680}$. For the sky position, we find that the truth is within the posterior contours in the three cases. We recall that the sky multimodality here is enhanced by the fact that we cut the signals to a short segment, weakening the degeneracy-breaking information coming from the inspiral; as a result, there is little difference between the two sky modes. At $M=10^{6}\Msol$, with also slightly higher SNRs (see Table~\ref{tab:nr_injections}), we start to see biases appearing. The masses are biased in terms of 2D contours in all three cases, with $\texttt{SXS:BBH:2128}$ the worst. The sky position is also more biased at high masses. The waveforms are longer in physical time, and we see that degeneracy breaking with the reflected sky position begins to happen. In the case of $\texttt{SXS:BBH:2128}$, $\lambda_{L}$ is at the edge of the $3\sigma$ contour, while in the case of $\texttt{SXS:BBH:2128}$, $\lambda_{L}$ is similarly shifted, but the degeneracy is also broken to the wrong sky mode, repeating the behaviour we first saw in Sec.~\ref{subsec:illustration_biases}.

This is confirmed by Table~\ref{tab:nr_nrsur_bias_residual} for the set of 12 simulations: the 1D bias-to-uncertainty ratios are much milder than in the FD study reported in Table~\ref{tab:set_biases_residual}: for $M=10^{6}\Msol$, the biases are largely at $1\sigma$ or below, with a few exceptions at a few $\sigma$. The residual SNRs are mostly below 10, with a worst value of 12.3 for $\texttt{SXS:BBH:2128}$. This indicates that, already at the close distance of $z=1$ that we are considering, \nrhybsur{} seems already almost good enough for the analysis of LISA MBHBs; that is to say, for a short merger signal, and within the limits of its training range. At $M=10^{7}\Msol$ however, biases become more significant, for instance up to $20\sigma$ for the masses in the cases $\texttt{SXS:BBH:3984}$ and $\texttt{SXS:BBH:2128}$. The sky position also shows higher biases of up to $7-8\sigma$. Finally, the residual SNRs now reach values $15-40$ at $z=1$, indicating significant residuals that would above detection threshold by themselves; they would pass below the threshold of $\SNR_{\rm resid }$ at around $z\sim 3$.

Table~\ref{tab:nr_nrsur_bias_residual} also shows that the reversal of hierarchy between the main and reflected sky modes happens in a handful of cases (which are not the same for the two mass values). The other sky modes, produced by the rule~\eqref{eq:jump_lambda}, are not found to be relevant. We recall that these last columns show where the max-likelihood lie, but not whether the difference between modes is enough for the true one to be excluded. This is exemplified by $\texttt{SXS:BBH:2680}$ at $M=10^{6}\Msol$: the max-likelihood is on the reflected sky mode, but the two modes have similar weight in the posterior, so the truth is still within the contours. At even higher SNR or with more degeneracy-breaking information from the inspiral, however, the true mode might become excluded.

In order to visualize better the waveform errors, we show the time-domain TDI signal and residuals in Fig.~\ref{fig:tdsignal_nr_nrhybsur_example}, picking $\texttt{SXS:BBH:2128}$ as an example; this simulation is among the worst of the set. We show the second-generation TDI channel $A_{2}$, and the residuals obtained in two ways: first, by directly comparing the \nrhybsur{} signal to the NR signal with no adjustment of the parameters (aside for an optimization of the phase $\varphi$, but not of time or polarization since the conventions used are the same); and second, by generating \nrhybsur{} at the best-fit parameters $\bm{\theta}_{\rm bf}$, which achieves a better fit at the expense of introducing biases in the parameters. We note that this TD data is not whitened as we did for the FD residuals in Fig.~\ref{fig:fd_residuals}, so the residuals shown do not translate directly to SNR; however, the PSD for TDI2 is relatively flat at low frequencies, so whitening would not change the picture drastically. We see that the residual are already good without parameter adjustment, consistently at $10^{-2}$ with respect to the signal, with the shift in parameters trying to reduce them further, mostly at merger for $M=10^{7}\Msol$, but also in the inspiral for $M=10^{6}\Msol$. 

\section{Discussion and Conclusion}\label{sec:discussion}

In this work, we explored the effect of waveform errors on the analysis of MBHBs with the future instrument LISA. Assessing systematic errors due to waveform mismodelling is important for the high-precision science of LISA, and remained less explored in the LISA case than it was for LVK or 3G instruments. We tried to address this question, limiting ourselves to the simpler case of spin-aligned circularized binaries, using two analysis settings. In the first, we relied on the state-of-the-art Fourier-domain waveforms \phenomxhm{}, \seobfive{} as templates (with the legacy models \seobfour{} and \phenomhm{} for comparisons) to analyze injections produced with \nrhybsur{}, spanning masses at $M=[10^{5}, 10^{6}, 10^{7}]\Msol$. The Fourier-domain setting allowed us to handle long inspiral signals at little extra cost, and to do Bayesian parameter esimation over a large number of simulations, exploring the parameter space. In the second setting, we worked in time-domain and restricted high-mass signals at $M=[10^{6}, 10^{7}]\Msol$ to short merger segments, which allowed us to inject Numerical Relativity waveforms directly, and \nrhybsur{} waveforms as templates.

Our primary conclusion is somewhat expected from previous knowledge on the mismatches between these waveforms, the existing studies on systematics in the context of ground-based instruments, and the very high SNRs that MBHBs will reach in the LISA data stream. For a reference redshift $z=1$, we find that using the Fourier-domain models we tested can lead to strongly significant biases. We found a strong dependency on total mass, with posteriors for the inspiral-dominated $M=10^{5}\Msol$ signals being much less affected by waveform errors. This hierarchy is the composite of two effects: first, the waveform errors, measured in an SNR-independent way with the mismatch, are worse at higher masses (particularly at $M=10^{7}\Msol$), which is expected as the merger has a richer structure and more relevant harmonics; second, the SNR is much higher at $M=[10^{6}, 10^{7}]\Msol$ than at $M=10^{5}\Msol$, mechanically making any given bias more significant. The residuals left by the improper waveform subtraction would have high SNRs at high massses, from a few tens at $M=10^{7}\Msol$ to $\sim 100$ at $M=10^{7}\Msol$, likely posing problem for the global fit analysis of LISA. All conclusions would be however less severe at higher redshift, $z=1$ corresponding rather to the low-end of the expected distributions of sources in the universe.

In our more limited time-domain study comparing Numerical Relativity signals to NR-surrogates, we found a much better performance of the waveform templates. Biases are down to a few-$\sigma$ level at $M=10^{6}\Msol$, but more significant at $M=10^{7}\Msol$. Residual SNRs are similarly much lower than for the templates tested in the Fourier-domain study. The comparison between the two studies is not entirely fair, because the time-domain is limited to a shorter segment around merger; at high masses, we expect the main conclusion to stand regardless.

We also highlighted a specificity of systematics for LISA: the presence of underlying degeneracies in the sky position of the source interacts with the systematic errors. A reversal of the hierarchy between the main sky mode and its secondaries was found to happen quite generically at high mass for the Fourier-domain study, and occasionally in the time-domain study with the more accurate NR-surrogate waveforms. This can also happen for hidden degeneracies: at the SNR level, the weak degeneracy-breaking features in the response could be enough to exclude the secondary modes, which would not show in parameter estimation results with perfect waveforms; but waveform errors at a level comparable to these degeneracy-breaking differences between modes can bring back the secondary modes, possibly with a confident exclusion of the true sky mode altogether.

We also did a limited exploration of simplified error measures that could be simpler to compute to assess waveform systematics. We compared our results to what would be flagged as significant errors according to themismatch criterion, finding that this diagnostic is indeed often pessimistic, but also quite often saturated. We did not investigate more refined error measures, like the one proposed in~\cite{Toubiana:2024car}. We also provided examples of bias computations using the Cutler-Vallisneri approach, and using a direct likelihood optimization scheme that tries to run a local optimizer instead of a sampler. We found that the Cutler-Vallisneri results lose accuracy for high-mass runs, and direct optimization, while more robust, was found to have some failures as well. More work would be needed to develop and qualify this kind of tools, which can provide a bias assessment much faster than our complete parameter estimation runs.

Our conclusions should not be suprising to the gravitational wave community: the fast, Fourier-domain production models need further improvements before being applied to the very high SNRs MBHB signals of LISA. Interestingly, we found that NR-surrogate waveforms are not too far from being accurate enough, when looking only at the merger part of the signal.

A crucial improvement of data analysis for LISA, already proposed multiple times in the literature~\cite{Bachhar:2024olc, Khan:2024whs, Kumar:2025nwb}, will be to include statistically-modelled waveform errors in the templates, and to marginalize over those errors. This could enlarge the posteriors, but ensure that the situation of confidently biased posteriors would be avoided. One specificity of LISA is that we can expect that, in some cases where the signal differences between degenerate sky modes are at the same level as the waveform errors being marginalized, previously unimodal sky posteriors would become multimodal; but this time, encompassing the true sky position within their contours.

Our study was done with a number of simplifications and limitations. First, we only considered aligned spins and circular orbits, while spin precession and eccentricity are expected to be present from astrophysical models. Based on mismatch studies and a number of LVK observations, we expect the spin-precessing and eccentric cases to be more challenging for waveform modelling. Staying within the range of NR-surrogate models, we also did not explore the near-extremal spin limit.

Putting the waveform errors in the context of the LISA global fit would be a welcome extension: do the residuals left by imperfect subtraction bias the analysis for other sources ? Investigating the concrete consequences of these waveform errors on the scientific products of LISA is also an open question. From an astrophysical point of view, percent-level biases in the estimated masses might not matter much, while a biased sky position could be catastrophic in the search for electromagnetic counterparts. For tests of General Relativity, we expect that waveform errors will play an important role. 

 \bibliographystyle{apsrev4-2}

 \begin{acknowledgments}

We would like to thank John G. Baker, Manuel Piarulli, Chantal Pitte, Sophia Yi, Maxence Corman, Alberto Mangiagli, Paola Delgado and Alexandre Toubiana for interesting and useful discussions around systematics. We are also thankful to the authors of the various waveform models that we use in this paper for making their codes available, for their availability and helpfulness. We also thank the authors of~\cite{Abbondanza_inprep} for agreeing to coordinate our article submissions. No generative AI was used in this paper.

 \end{acknowledgments}

 \appendix

 \section{Mismatch definitions}\label{app:mismatch_definition}
 
In the way the instrumental response of a LIGO-type instrument is written, the observed strain is given from the $h_{+,\times}$ polarizations by
\be
	h_{\rm strain} = F_{+}(\theta,\phi,\psi) h_{+} +  F_{\times}(\theta,\phi,\psi) h_{\times}\,,
\ee
where $(\theta,\phi)$ are the sky localization of the source in the detector frame (with the detector's orthogonal arms along $(x,y)$) and $\psi$ is the polarization angle. Explicitly, the pattern functions read
\begin{subequations}
\begin{align}
	 F_{+}(\theta,\phi,0) &= \frac{1}{2} (1 + \cos^{2} \theta) \cos 2\phi\,,\\
	 F_{\times}(\theta,\phi,0) &= \cos \theta \sin 2\phi\,, \\
	 F_{+}(\theta,\phi,\psi) &= \cos 2\psi F_{+}(\theta,\phi,0) + \sin 2\psi F_{\times}(\theta,\phi,0) \,,\\
	 F_{\times}(\theta,\phi,\psi) &= -\sin 2\psi F_{+}(\theta,\phi,0) + \cos 2\psi F_{\times}(\theta,\phi,0) \,.
\end{align}
\label{eq:def_pattern_functions}
\end{subequations}
In the LISA case, the instrumental response is different. However, in the limit of low frequencies (see Sec.~II~E of~\cite{Marsat:2020rtl}), the response becomes equivalent to having two LIGO-type detectors rotated from each other by an angle of $\pi/4$, set in rigid motion due to the LISA orbit.

\subsection{Polarization-maximized $h_{+},h_{\times}$ mismatch}

In this approach, both polarizations $h_{+}$ and $h_{\times}$ are taken into account separately in the definition of a combined overlap. The logic here is that we require both polarizations to agree in order to consider that the match between two waveforms is good. Since the angular average of the pattern functions is identical, $\langle F_{+}\rangle_{\theta, \phi, \psi} = \langle F_{\times}\rangle_{\theta, \phi, \psi} = 1/5$, we can also see this as considering an observation with a pair of detectors measuring both polarizations, and replacing the instrumental response by its average for both polarizations. This is the convention used for mismatches in the NR-surrogate literature; we follow here App.~D of~\cite{Blackman:2017dfb}\footnote{This convention for the mismatch might have been defined and/or in use elsewhere.}.

We define a combined inner product for both polarizations as
\be
	(h^{1} | h^{2})_{+\times} \equiv (h^{1}_{+} | h^{2}_{+}) + (h^{1}_{\times} | h^{2}_{\times}) \,,
\ee
and write out explicitly the effect of a polarization change as a rotation of $(h_{+}, h_{\times})$ by the angle $2\psi$:
\begin{subequations}
\label{eq:polarization_rotation}
\begin{align}
	h_{+}(\psi) &= \cos 2\psi \, h_{+}(\psi=0) - \sin 2\psi \, h_{\times} (\psi=0) \,,\\
	h_{\times}(\psi) &= \sin 2\psi \, h_{+}(\psi=0) + \cos 2\psi \, h_{\times} (\psi=0) \,.
\end{align}
\end{subequations}
This convention corresponds to~\cite{Marsat:2020rtl}: if $h_{+,\times}(\psi=0)$ are the waveform components in the wave-frame polarization basis defined from the source-frame as $(\bm{p},\bm{q}) = (\bm{e}^{S}_{\theta},\bm{e}^{S}_{\phi})$, then $h_{+,\times}(\psi)$ are the waveform components on the detector-frame basis $(\bm{u},\bm{v})$.

We will define the match as optimized over a time, phase and polarization shift. Although time and phase are customarily optimized over in waveform modelling because they might have different conventions for different models, optimizing over polarization is less necessary -- although doing so eliminates the discrete convention ambiguity of the choice of $(\bm{p},\bm{q})$ to define $h_{+},h_{\times}$, with two definitions in the literature resulting in a global sign change in the $h_{\ell m}$, or a change of $\pi/2$ in the polarization. The match we will use is, for a template $h=(h_{+}, h_{\times})$ compared to a reference $h^{0}$:
\be
	\mathrm{M}_{+\times} = \mathrm{max}_{ \Delta t, \varphi, \psi} \frac{(h | h^{0})_{+\times}}{\sqrt{(h | h)_{+\times}} \sqrt{(h^{0} | h^{0})_{+\times}}} \,,
	\label{eq:def_match_pluscross}
\ee
with the inner product~\eqref{eq:def_innerproduct}, using for $S_{n}$ the sky-averaged sensitivity of the instrument~\cite{Robson:2018ifk, Babak:2021mhe}.

It is convenient to use a complex overlap for complex strains defined as $\mathsf{h} \equiv h_{+} - i h_{\times}$, similar to~\eqref{eq:def_innerproduct} but without the assumption that the signal considered is real, and therefore restoring the negative frequencies:
\be\label{eq:def_overlap_complex}
	\langle \mathsf{h}^{1} | \mathsf{h}^{2} \rangle = 2 \int_{-\infty}^{+\infty} \frac{df}{S_{n}(f)} \; \tilde{\mathsf{h}}^{1}(f) \tilde{\mathsf{h}}^{2}(f)^{*} \,,
\ee
which using $\tilde{h}_{+,\times}(-f) = \tilde{h}_{+,\times}(f)^{*}$ for real signals can also be written more explicitly as
\be
	\langle \mathsf{h}^{1} | \mathsf{h}^{2} \rangle = ( h^{1}_{+} | h^{2}_{+} ) + ( h^{1}_{\times} | h^{2}_{\times} ) + i \left[ ( h^{1}_{+} | h^{2}_{\times} ) - ( h^{1}_{\times} | h^{2}_{+} ) \right] \,.
\ee
In particular,
\be
	(h^{1} | h^{2})_{+\times} = \mathrm{Re} \, \langle \mathsf{h}^{1} | \mathsf{h}^{2} \rangle \,,
\ee
and the norms are identical with both overlaps,
\be
	(h | h)_{+\times} = \langle \mathsf{h} | \mathsf{h} \rangle \geq 0 \,.
\ee
For the complex strain, the relation~\eqref{eq:polarization_rotation} translates as
\be
	\mathsf{h}(\psi) = e^{-2i\psi} \mathsf{h}(\psi = 0) \,.
\ee
The $+\times$-match is then
\begin{align}
	\mathrm{M}_{+\times} &= \mathrm{max}_{ \Delta t, \varphi, \psi} \frac{\mathrm{Re} \left[ e^{-2i\psi} \langle \mathsf{h}(\Delta t, \varphi, \psi = 0) | \mathsf{h^{0}} \rangle \right]}{ \sqrt{\langle \mathsf{h} | \mathsf{h} \rangle (\varphi)} \sqrt{\langle \mathsf{h}^{0} | \mathsf{h}^{0} \rangle}} \nn\\
	&= \mathrm{max}_{ \Delta t, \varphi} \frac{ \left| \langle \mathsf{h}(\Delta t, \varphi, \psi = 0) | \mathsf{h^{0}} \rangle \right| }{ \sqrt{\langle \mathsf{h} | \mathsf{h} \rangle (\varphi)} \sqrt{\langle \mathsf{h}^{0} | \mathsf{h}^{0} \rangle}} \,,
\label{eq:result_match_pluscross}
\end{align}
since the maximization over $\psi$ amounts to taking the absolute value. The mismatch that we report in figures is $\mathrm{MM}_{+\times} = 1- \mathrm{M}_{+\times}$. The template SNR in the denominator $\langle \mathsf{h} | \mathsf{h} \rangle (\varphi)$ only depends on $\varphi$, a dependency that comes from the inclusion of higher harmonics beyond the $(2,2)$. If the max is achieved for certain values $(\Delta t^{*}, \varphi^{*})$, the optimal polarization shift is
\be
	\psi^{*} = \frac{1}{2} \mathrm{Arg} \left[ \langle \mathsf{h}(\Delta t^{*}, \varphi^{*}, \psi = 0) | \mathsf{h^{0}} \rangle \right] \; \mathrm{mod} \; \pi \,.
\ee

\subsection{Single detector, orientation and polarization-maximized mismatch}

In this approach to the definition of the mismatch, we consider the single-detector strain $h_{\rm strain}$, with the instrumental response represented by pattern functions as defined in~\eqref{eq:def_pattern_functions}. The mismatch is then optimized analytically over polarization and sky position, as well as for time and phase redefinitions; this is in principle more forgiving than requiring that both $h_{+},h_{\times}$ match. This approach has been used in the SEOB literature, among others (see Sec.~III of~\cite{Cotesta:2018fcv} and related papers).

Instead of working with $F_{+},F_{\times}$, we introduce $(\mathcal{A}(\theta,\phi), \kappa(\theta,\phi,\psi))$ such that
\be
	 \mathcal{A} = \sqrt{F_{+}^{2} + F_{\times}^{2}} \,,	\quad e^{i \kappa} = \frac{F_{+} + i F_{\times}}{\mathcal{A}}\,,
\ee
so that the strain now reads (we now use $h$ instead of $h_{\rm strain}$):
\be
	h \equiv h_{\rm strain} = \mathcal{A} \left(\cos \kappa \, h_{+} + \sin\kappa \, h_{\times} \right) \,.
\ee

The single-detector optimized match between a signal $h_{+},h_{\times}$ and a reference strain $h_{0}$ is defined as an optimization over $(\Delta t, \varphi)$ affecting the polarizations and $(\theta,\phi,\psi)$ affecting the response:
\be
	\mathrm{M}_{\kappa} (h, h_{0}) = \mathrm{max}_{\theta, \phi, \psi, \Delta t, \varphi} \frac{(h|h_{0})}{\sqrt{(h|h)} \sqrt{(h_{0}|h_{0})}} \,,
	\label{eq:defmatch}
\ee
and the mismatch is $\mathrm{MM}_{\kappa} = 1-\mathrm{M}_{\kappa}$. Optimization  first over the parameters $(\theta, \phi, \psi)$, we need to compute, for each value of $(\Delta t, \varphi)$,
\begin{align}
	\mathrm{m} (\Delta t , \varphi) = \mathrm{max}_{\theta, \phi, \psi} \frac{(h|h_{0})}{\sqrt{(h|h)} \sqrt{(h_{0}|h_{0})}} \,.
	\label{eq:defminimatch}
\end{align}

From the structure of Eq.~\eqref{eq:defmatch}, we can use the normalized signal $\hat{h}_{0} = h_{0} / \sqrt{(h_{0}|h_{0})}$, and the response amplitude $\mathcal{A}$ scales out: if $\overline{h} = h / \mathcal{A}$ (not normalized), we have
\begin{align}
	& \mathrm{m} (\Delta t , \varphi) = \mathrm{max}_{\theta, \phi, \psi} \frac{(\overline{h}|\hat{h}_{0})}{\sqrt{(\overline{h}|\overline{h})}} \,, \nn\\
	& = \mathrm{max}_{\kappa} \frac{\cos \kappa (h_{+} | \hat{h}_{0}) + \sin \kappa (h_{\times} | \hat{h}_{0})} {\sqrt{\cos^{2} \kappa (h_{+} | h_{+}) + 2 \cos  \kappa \sin \kappa (h_{+} | h_{\times}) + \sin^{2} \kappa (h_{\times} | h_{\times})}}  \,,
	\label{eq:defminimatch}
\end{align}
since $\kappa (\theta, \phi, \psi)$ spans all values of $\kappa$ when varying $(\theta, \phi, \psi)$.

In order to rewrite the numerator, we introduce the notations
\begin{subequations}
\begin{align}
	 \alpha &= \sqrt{(h_{+} | \hat{h}_{0})^{2} + (h_{\times} | \hat{h}_{0})^{2}} \,,\\
	 \xi &= \mathrm{Arg} \left[  (h_{+} | \hat{h}_{0}) + i (h_{\times} | \hat{h}_{0}) \right]\,,
\end{align}
\label{eq:defalphaxi}
\end{subequations}
For the denominator, we define
\begin{subequations}
\begin{align}
	 a_{\pm} &= \frac{1}{2} \left( (h_{+} | h_{+}) \pm (h_{\times} | h_{\times}) \right) \,,\\
	 b &= (h_{+} | h_{\times}) \,.
\end{align}\label{eq:defapmb}
\end{subequations}
and also
\begin{subequations}
\begin{align}
	 \beta &= a_{+} \,,\\
	 \gamma &= \sqrt{a_{-}^{2} + b^{2}} \,, \\
	 \sigma &= \mathrm{Arg} \left[a_{-} + i b\right] \,.
\end{align}
\label{eq:defbetagammasigma}
\end{subequations}
We these redefinition, we obtain that $\mathrm{m} (\Delta t , \varphi) = \mathrm{max}_{\kappa} F(\kappa)$ with
\be
	F(\kappa) = \frac{\alpha \cos (\kappa - \xi) }{\sqrt{\beta + \gamma \cos (2\kappa - \sigma)}} \,.
\ee

The extremum of $F^{2}(\kappa)$ is found to be at $\kappa^{*}$, given as
\be
	\tan\kappa^{*} = \frac{\beta \sin\xi + \gamma \sin(\xi-\sigma)}{\beta \cos\xi - \gamma \cos(\xi-\sigma)} \,.
	\label{eq:tankappastar}
\ee
Note that $\kappa^{*}$ defined in this way is ambiguous $\mathrm{mod} \; \pi$, corresponding to a change of sign of $F(\kappa^{*})$. Replacing $\kappa^{*}$ and selecting the positive sign for the maximum, this gives the final result for the orientation-averaged match~\eqref{eq:defminimatch} as:
\be
	\mathrm{m} (\Delta t , \varphi) = \alpha \frac{\sqrt{\beta - \gamma \cos(2\xi - \sigma)}}{\sqrt{\beta^{2} - \gamma^{2}}} \,,
	\label{eq:matchresult}
\ee
with $(\alpha,\xi)$ given by Eq.~\eqref{eq:defalphaxi} and $(\beta,\gamma,\sigma)$ are given by Eqs.~\eqref{eq:defbetagammasigma} and~\eqref{eq:defapmb}. The condition $\mathrm{m} \leq 1$ is clear from its definition~\eqref{eq:defminimatch}, less so from this expression. Note that from~\eqref{eq:defbetagammasigma} and the Cauchy-Schwartz inequality, we always have $\gamma^{2} \leq \beta^{2}$. The singular case corresponds to the case where $h_{+},h_{\times}$ are colinear in the vector space of signals. In that limit, $\beta - \gamma \rightarrow 0$, $\sigma \rightarrow \pi/2$ and $\xi \rightarrow \pm \pi/4$, so that the numerator of~\eqref{eq:matchresult} also goes to 0 and compensates for the singular behaviour.

The final $\kappa$-match is then
\be\label{eq:result_kappa_match}
	\mathrm{M}_{\kappa} (h, h_{0}) = \mathrm{max}_{\Delta t, \varphi} \mathrm{m} (\Delta t , \varphi) \,.
\ee

\subsection{Implementation}

In the Fourier domain, using the symmetry $h_{\ell, -m} = (-1)^{\ell} h_{\ell, m}^{*}$ for non-precessing orbits and the fact that (in the Fourier convention of~\cite{Marsat:2020rtl}) $\tilde{h}_{\ell m} (f) \simeq 0$ for $m<0$, $f>0$, we have:
\be
	\tilde{h}_{+,\times} (f) = \sum_{\ell} \sum_{m>0} K_{\ell m}^{+, \times} \tilde{h}_{\ell m} (f) \quad \text{for} \quad f>0\,.
\ee
With the coefficients
\begin{subequations}\label{eq:def_Kpluscross_lm}
\begin{align}
	K_{\ell m}^{+} (\iota,\varphi) &=\frac{1}{2} \left( \sYlm (\iota,\varphi) + (-1)^{\ell} \sYlminusmstar (\iota,\varphi) \right) \,,\\
	K_{\ell m}^{\times} (\iota,\varphi) &= \frac{i}{2} \left( \sYlm (\iota,\varphi) - (-1)^{\ell} \sYlminusmstar (\iota,\varphi) \right) \,.
\end{align}
\end{subequations}
The explicit dependence in $\varphi$ is $K_{\ell m}^{+,\times} (\iota,\varphi) \propto \exp[i m \varphi]$.

In both cases, the mismatch will depend on the phase of the reference signal $\varphi_{0}$: as soon as other harmonics beyond the dominant $(2,2$ are considered, the morphology of the signal (and its SNR) are affected by the phase. In the case of the $\kappa$-mismatch, the sky position and polarization  chosen for the reference signal also have an influence, so that $\kappa_{0}$ must be specified. The reference inclination $\iota_{0}$ has a strong influence, and in all cases we fix $\iota = \iota_{0}$ when computing mismatches.

In order to compute both results~\eqref{eq:result_match_pluscross} and~\eqref{eq:result_kappa_match}, the remaining optimization on $(\Delta t, \varphi)$ must be done numerically. Here, we treat the instrument response as static, and so that the only terms that depend on $\Delta t$ are the cross-terms between the template $h$ and the reference $h_{0}$. This dependence on the timeshift could be computed by taking the IFFT of the integrand of all inner products; however, one might want more resolution in $\Delta t$ than one Nyquist sample, and the values for large time shifts are not relevant. Inner products that are not cross-terms between the template are still functions of $\varphi$.

In practice, we start with a guess $\Delta t_{\rm guess}$ of the optimal timeshift, using only the $(2,2)$ harmonic. We then decompose cross-terms as a sum over the $(\ell,m)$ harmonics of the template, compute directly the overlaps for a dense set of time shifts near $\Delta t = \Delta t_{\rm guess}$ (the extent of which is tuned by hand to the total mass $M$ in our LISA case), and represent the result with a cubic spline interpolant. To evaluate for a given pair $(\Delta t, \varphi)$, we evaluate the cubic splines in $\Delta t$ for the (complex) mode overlaps in cross-terms, then recombine all terms according to~\eqref{eq:def_Kpluscross_lm}. This makes the evaluation at this stage very fast.

We then optimize in $(\Delta t, \varphi)$ using a Nelder-Mead algorithm, initializing at several values of the phase $\varphi$ to account for approximate degeneracies. We found that the optimization is very robust in 2D, with the only delicate choice being the width of the interval to consider in $\Delta t$, that we found to be mass-dependent (and not simply a fixed length in geometric units $\Delta t/M$).

\bibliography{refs.bib}

\end{document}